\documentclass[10pt,a4paper,reqno]{amsart}
\usepackage[a4paper,hmargin=30mm,textheight=584pt,includehead,vcentering]{geometry}
\usepackage[foot]{amsaddr}
\usepackage[T1]{fontenc}
\usepackage{lmodern}
\usepackage[expansion=false]{microtype}
\usepackage{amssymb,mathtools}
\usepackage{booktabs,tikz,needspace}
\usetikzlibrary{arrows.meta,positioning}

\usepackage[colorlinks=true,pdfpagelabels=true]{hyperref}
\hypersetup{linkcolor=blue!35!black,citecolor=blue!35!black,urlcolor=blue!45!black}
\hypersetup{pdftitle={Sharp upper bounds for Bermudan puts from European option smiles}}
\hypersetup{pdfsubject={Robust optimal stopping, martingale transport and semi-static hedging}}
\hypersetup{
  colorlinks=true,
  pdfpagelabels=true,
  pdfpagelayout==TwoColumnRight,
  pdftitle={},
  pdfauthor={© Sven Karbach},
  pdfsubject={},
  pdfkeywords={}
}

\numberwithin{equation}{section}

\theoremstyle{plain}
\newtheorem{theorem}{Theorem}[section]
\newtheorem{lemma}[theorem]{Lemma}
\newtheorem{proposition}[theorem]{Proposition}
\newtheorem{corollary}[theorem]{Corollary}
\theoremstyle{definition}
\newtheorem{definition}[theorem]{Definition}
\newtheorem{remark}[theorem]{Remark}
\newtheorem{assumption}[theorem]{Assumption}
\newtheoremstyle{example}
  {.3\baselineskip}{.3\baselineskip}{\normalsize}{0pt}
  {\bfseries}{.}{5pt plus 1pt minus 1pt}{}
\theoremstyle{example}
\newtheorem{example}[theorem]{Example}

\newcommand{\R}{\mathbb R}
\newcommand{\E}{\mathbb E}
\newcommand{\Prob}{\mathbb P}
\newcommand{\ind}{\mathbf 1}
\newcommand{\cx}{\preceq_{\mathrm{cx}}}
\newcommand{\icx}{\preceq_{\mathrm{icx}}}
\newcommand{\co}{\operatorname{co}}
\newcommand{\mass}[1]{\lvert #1\rvert}
\newcommand{\pair}[2]{\langle #1,#2\rangle}
\newcommand{\Zset}{\mathcal Z}
\newcommand{\Adm}{\mathcal A}
\newcommand{\Rel}{\mathcal R}
\newcommand{\Gop}{\mathcal G}
\newcommand{\Top}{\mathcal T}
\newcommand{\Chain}{\mathcal C}
\newcommand{\Lip}{\mathcal F}
\newcommand{\dxi}{\Delta x_i}
\newcommand{\lc}{\mathrm{lc}}
\newcommand{\doi}[1]{\href{https://doi.org/#1}{doi:\,#1}}

\newcommand{\interior}[1]{({\kern0pt#1})^{\textnormal{o}}}

\title[Sharp upper bounds for Bermudan puts]{Sharp upper bounds for Bermudan puts from European option smiles}
\author[Sven Karbach]{%
  \NoCaseChange{{\normalsize\textsc{Sven Karbach}}}\\
  \NoCaseChange{{\normalfont\small[\texttt{sven@karbach.org}]}}}
\hypersetup{pdfauthor={Sven Karbach}}
\date{}
\address{\today{}, Korteweg-de Vries Institute for Mathematics and Informatics Institute, University
of Amsterdam, The Netherlands.}

\begin{document}

\begin{abstract}
We determine the largest price of a Bermudan put consistent with the European option smiles at its $n$ exercise dates. We maximize a concave function of the $n-1$ cumulative probabilities of early exercise. Subsequently, given these probabilities, we exercise on the surviving paths with the lowest prices and take the shadow in the next marginal of the stock law on all paths exercised so far. Among all models and rules with these probabilities, the construction minimizes that law in increasing convex order simultaneously at every date. At a maximizer it gives an optimal model. We construct a semi-static superhedge of the same cost that trades stock only after exercise. For integrable marginals, the forward and finitely many European calls suffice to recover the upper price. The number of strikes needed is bounded in terms of $n$ alone.

\end{abstract}
\maketitle

\vspace{-10mm}

\section{Introduction}\label{sec:introduction}

Consider a Bermudan put option with three exercise dates. By the Breeden--Litzenberger formula, the European option smile at the second exercise date determines the marginal law of the discounted stock price, denoted by $X_2$. Pricing the right to exercise then, however, requires the distribution of $X_2$ restricted to paths on which the holder waited at the first date. Moreover, the choice of those continuing paths simultaneously constrains how $X_2$ can be coupled with the terminal price $X_3$. This coupling between early exercise and future price dynamics is the central challenge of model-independent Bermudan pricing. Formally, we seek the largest price over all martingales with prescribed marginals $\mu_1\cx\cdots\cx\mu_n$ and all stopping times in their underlying filtrations~\cite{HN17,ADOT}. 

In the three-date setting, the upper bound can be expressed in terms of cumulative exercise probabilities $0\le p\le q\le1$. Fix such a pair $(p,q)$, take the lowest mass $p$ of $\mu_1$, and define its so called \emph{shadow} in $\mu_2$, i.e. the least dispersed feasible destination of that mass~\cite{BJ16}. Next, add the lowest mass $q-p$ of the remainder of $\mu_2$ and take the shadow of the resulting sum in $\mu_3$, and denote this final measure by $\beta_3^{p,q}$. For $P_\mu$ and $C_\mu$ denoting the put and call prices under a measure $\mu$, we obtain:
\begin{equation}\label{eq:headline}
 U=\max_{0\le p\le q\le1}
 \Bigl\{P_{\mu_3}(K_3)+(K_1-K_2)p+(K_2-K_3)q-C_{\beta_3^{p,q}}(K_3)\Bigr\}.
\end{equation}
To see why cumulative probabilities arise naturally, replace each early payoff by a signed payoff $K_i-X_i$, while keeping the put payoff $(K_3-X_3)^+$ for paths that reach  their maturities. Exercising on or before date $i$ locks in the strike difference $K_i-K_{i+1}$ due to subsequent stock gains have mean zero by the martingale property. At the same time, rewriting the terminal payoff as $(K_3-X_3)^+=K_3-X_3+(X_3-K_3)^+$ shows that paths exercised early give up the embedded call component $(X_3-K_3)^+$, which produces the final term in \eqref{eq:headline}. For fixed $p$ and $q$, the shadow construction maximizes this signed payoff. Because deferring an out-of-the-money exercise can alter $p$ and $q$, maximizing over all $0\le p\le q\le1$ recovers the put price.

\subsection*{Exercise and hedging}
\begin{figure}[t]
 \centering
 \begin{tikzpicture}[font=\footnotesize,>=Stealth,
   box/.style={draw=black!60,rounded corners=2pt,minimum height=7mm,inner sep=3pt,align=center},
   ex/.style={box,fill=black!12},al/.style={box,fill=white}]
 \node[ex] (bi) at (0,1.25) {exercised before $i$\\$\beta_i$};
 \node[al] (si) at (0,-0.25) {alive before $i$\\$\mu_i-\beta_i$};
 \node[ex] (ei) at (5.3,1.25) {exercised by $i$\\$\eta_i=\beta_i+L(\mu_i-\beta_i)$};
 \node[al] (ai) at (5.3,-0.25) {alive after $i$\\$\mu_i-\eta_i$};
 \node[ex] (bn) at (10.6,1.25) {exercised before $i+1$\\$\beta_{i+1}=S^{\mu_{i+1}}(\eta_i)$};
 \node[al] (sn) at (10.6,-0.25) {alive before $i+1$\\$\mu_{i+1}-\beta_{i+1}$};
 \draw[->] (bi) -- node[above,font=\scriptsize]{keep} (ei);
 \draw[->] (si.north east) -- node[pos=.5,above,sloped,font=\scriptsize]{lowest slice} (ei.south west);
 \draw[->] (si) -- node[below,font=\scriptsize]{rest} (ai);
 \draw[->,thick] (ei) -- node[above,font=\scriptsize]{shadow} (bn);
 \draw[->,dashed] (ai) -- node[below,font=\scriptsize,align=center]{any martingale\\kernel} (sn);
 \node[font=\scriptsize] at (0,2.15) {date $i$, before decision};
 \node[font=\scriptsize] at (5.3,2.15) {date $i$, after decision};
 \node[font=\scriptsize] at (10.6,2.15) {date $i+1$};
 \end{tikzpicture}
 \caption{The two populations of the extremal model. The exercised population receives the lowest-priced survivors and is transported to its shadow. The survivors may follow any martingale kernel between the residual marginals, and the hedge of Theorem~\ref{thm:B} holds no stock on them.}
 \label{fig:populations}
\end{figure}
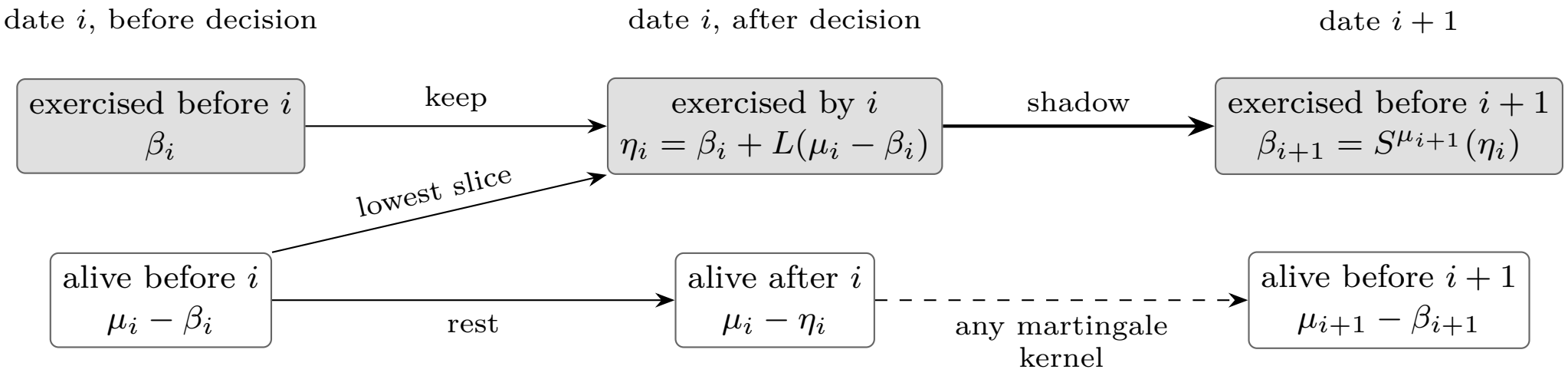

Throughout this paper, the hedger of the Bermudan put option observes exercise announcements as they occur, and the discounted strikes $K_1,\dots,K_n$ may appear in any order. Our contributions fall into four main parts:

First, in Theorem~\ref{thm:A} we extend the comparison underlying \eqref{eq:headline} to an arbitrary number of exercise dates. For prescribed exercise probabilities, our shadow recursion minimizes the stock law on exercised paths in the increasing convex order, accounting for the fact that the means of competing sublaws may differ, both before and after each decision (see Figure~\ref{fig:populations} below for an illustration of the setting). The resulting objective is concave in the exercise probabilities, and the sublaws at any maximizer can be assembled into an attaining martingale, see Theorem~\ref{thm:price}.

Second, we characterize when the optimal stopping rule and martingale coupling admit a simple structure. When the marginals prior to maturity are atomless, the holder need only use the natural price filtration. If, in addition, the exercised paths fill a lower tail at every date, then successive left-curtain couplings are optimal. By contrast, whenever surviving paths lie between two separated groups of exercised paths, successive left-curtain couplings can be strictly suboptimal as shown in Example~\ref{ex:mixing}.

Third, we establish a structural relaxation and an explicit superhedging duality. In Theorem~\ref{thm:relax}, we show that for rewards that are convex from the second date onwards, dropping the martingale constraint on surviving paths leaves the upper value unchanged, as well as in dual formulation, restricting stock trading to paths that have already been exercised leaves the superhedging infimum unchanged. For puts with arbitrary positive weights, a chain of convex functions yields a superhedge attaining that infimum, see Theorem~\ref{thm:B}, and our pricing recursion continues to apply whenever the weights are nonincreasing.

Finally, we obtain sharp computational reductions: Given call quotes on a common grid of $J+1$ knots spanning the supports, linear interpolation attains the largest price among all completions for convex rewards \cite[Theorems~1--2]{HN17}. Whereas the price-and-regime model of Hobson and Neuberger requires $O(nJ^2)$ transition variables on such a grid, our linear program for puts with nonincreasing weights uses only $O(nJ)$ variables. Starting instead from full Option smiles, we show in Corollary~\ref{cor:panel} that a finite, smile-dependent selection of strikes suffices to recover the exact upper price for unit-weight puts, even when the supports are unboundedv.

\subsection*{Related literature}
For two exercise dates, Hobson and Norgilas~\cite{HN19,HNAtoms} construct the optimal put model and hedge and treat randomization at atoms. For more general convex rewards they reduce the hedge to a convex majorant and obtain explicit solutions under a dispersion condition~\cite{HN25}. Lim \cite[Theorem~1.1]{Lim23} shows that every optimum for certain two-date rewards with strictly convex continuation payoff is nonrandomized. Corollary~\ref{cor:canonical} guarantees one such rule for puts with atomless marginals before maturity.

The choice of filtration in robust American option pricing is studied in \cite{HN16,HN17}. Pricing--hedging duality under model uncertainty has been developed using randomized models and enlarged spaces \cite{BHZ15,BZ17,ADOT}, with extensions to multiple actions \cite{AGLZ} and continuous time \cite{GO25}. Cox and Hoeggerl \cite{CH16} study arbitrage relations between American and European puts.

In the proofs, use the shadow of Beiglb\"ock and Juillet \cite{BJ16}, its associativity and its potential representation \cite{BHN}. Related results concern shadow couplings \cite{BJ21}, iterated shadows in multi-period transport \cite{NST} and stability \cite{Juillet16,BJMP}. Guo and Ob\l{}\'oj \cite{GuoObloj19} give convergent discretizations for general martingale transport. Misirpashayev \cite{Mis26} uses shadows in a recursion for the sharp lower price of Bermudan options with convex continuation rewards.

\section{Setting}\label{sec:market}
\subsection{Measures and orders}
All measures are finite nonnegative Borel measures on $\R$ with finite first moment. We write $\mass{\lambda}$ for the mass of $\lambda$, $\pair{\lambda}{f}=\int f\,d\lambda$, and $\lambda\le\rho$ for the setwise order. Let
\[
 c_k(x)=(x-k)^+,\qquad C_\lambda(k)=\pair{\lambda}{c_k},
 \qquad P_\lambda(k)=\int(k-x)^+\,\lambda(dx).
\]
Then $\lambda\cx\rho$ means $\mass\lambda=\mass\rho$ and $\pair{\lambda}{f}\le\pair{\rho}{f}$ for every convex $f$ of linear growth, and $\lambda\icx\rho$ means $\mass\lambda=\mass\rho$ and the same inequality for every nondecreasing convex $f$ of linear growth. For measures of equal mass, $\lambda\icx\rho$ holds if and only if $C_\lambda\le C_\rho$, and $\lambda\cx\rho$ holds if and only if, in addition, the means agree \cite[Sections~3.A and~4.A]{SS07}. By Strassen's theorem \cite{Strassen}, $\lambda\cx\rho$ if and only if $\rho=\lambda P$ for a martingale kernel $P$, that is, a kernel with $\int y\,P(x,dy)=x$.

\subsection{Models, exercise rules and the upper price}
There are $n\ge2$ exercise dates. In discounted units the payoff at date $i$ is $g_i(x)=(K_i-x)^+$ with real strikes $K_i$, and $\delta_i=K_i-K_{i+1}$.

\begin{assumption}\label{ass:marginals}
The laws $\mu_1,\dots,\mu_n$ are integrable probability measures on $\R$ with common mean $m$ and $\mu_1\cx\mu_2\cx\cdots\cx\mu_n$.
\end{assumption}

\begin{definition}\label{def:model}
A \emph{calibrated model} is a filtered probability space $(\Omega,\mathfrak F,(\mathfrak F_i)_{i=0}^n,\Prob)$ with trivial $\mathfrak F_0$, carrying an adapted integrable process $X$ with $X_0=m$, $\E[X_{i+1}\mid\mathfrak F_i]=X_i$ for $0\le i<n$, and $X_i\sim\mu_i$ for $1\le i\le n$. An \emph{exercise rule} is an $(\mathfrak F_i)$-stopping time $\tau$ with values in $\{1,\dots,n\}$. The \emph{upper price} is
\begin{equation}\label{eq:robust}
 U(\boldsymbol\mu)=\sup_{\text{models}}\ \sup_{\tau}\ \E[g_\tau(X_\tau)].
\end{equation}
\end{definition}

The underlying filtration may be strictly larger than the natural filtration of the price process, allowing in particular for auxiliary information used to randomize exercise, and any information available prior to the first decision can simply be revealed at date one. By a smile, we mean the full arbitrage-free call or put price curve expressed in the common numeraire, which uniquely determines each marginal $\mu_i$. Allowing the discounted strikes to appear in any order is financially natural, as a fixed nominal strike yields decreasing discounted strikes under positive interest rates and increasing ones under negative rates.

Note that the same framework accommodates deterministic cash dividends and a deterministic discount factor $B(t)$. Letting $A(t)$ denote the cumulative present value of dividends paid up to time $t$, the discounted gains process $X_t = B(t)S_t + A(t)$ is a martingale, and a put with nominal strike $K$ has discounted payoff $(B(t_i)K + A(t_i) - X_{t_i})^+$. Finally, the corresponding results for Bermudan calls follow immediately by reflection, since $Y = -X$ is again a martingale and $(X - K)^+ = (-K - Y)^+$.

\subsection{Semi-static superhedges}
\begin{definition}\label{def:hedge}
A \emph{semi-static strategy} consists of $\mu_i$-integrable static payoffs $H_i\colon\R\to\R$, bought at time zero for $\pair{\mu_i}{H_i}$ and paid at date $i$, and bounded Borel stock holdings $\Delta_i(x_1,\dots,x_i;d_1,\dots,d_i)$ over $(i,i+1]$, $1\le i<n$, where $d_j=\ind_{\{\tau\le j\}}$ records the announcement of exercise at or before $j$. It is a \emph{superhedge} if, for every path $x\in\R^n$ and every exercise date $j$, with $d_i=\ind_{\{j\le i\}}$,
\[
 \sum_{i=1}^nH_i(x_i)+\sum_{i=1}^{n-1}\Delta_i(x_1,\dots,x_i;d_1,\dots,d_i)(x_{i+1}-x_i)\ \ge\ g_j(x_j).
\]
Its cost is given by the sum $\sum_i\pair{\mu_i}{H_i}$.
\end{definition}
The discounted cash may be carried or borrowed through maturity and bounded holdings have zero expected gains in every calibrated model, so every superhedge costs at least $U(\boldsymbol\mu)$.

\section{Reduction to sublaws}\label{sec:sublaws}
\subsection{Sublaws of an exercise rule}
We record the stock price and whether the holder has exercised, as in the two-regime models of Hobson and Neuberger \cite{HN17}. Convex order lets us work directly with the corresponding submeasures.
\begin{definition}\label{def:sublaws}
Let $\Adm$ be the set of tuples $(\eta,\beta)=(\eta_1,\dots,\eta_{n-1};\beta_1,\dots,\beta_n)$ of measures such that
\begin{enumerate}
\item[(a)] $\beta_1=0$, $\beta_i\le\eta_i\le\mu_i$ for $i<n$, and $\beta_n\le\mu_n$.
\item[(b)] $\eta_i\cx\beta_{i+1}$ for $i<n$ \quad (exercised paths).
\item[(c)] $\mu_i-\eta_i\cx\mu_{i+1}-\beta_{i+1}$ for $i<n$ \quad (alive paths).
\end{enumerate}
Let $\Rel\supseteq\Adm$ be the set defined by (a) and (b) only. For $(\eta,\beta)\in\Rel$ put $z_i=\mass{\eta_i}=\mass{\beta_{i+1}}$ and
\begin{equation}\label{eq:Psi}
 \Psi(\eta,\beta)=\sum_{i<n}\pair{\eta_i-\beta_i}{g_i}+\pair{\mu_n-\beta_n}{g_n}.
\end{equation}
\end{definition}

We obtain the following sublaw representation:

\begin{lemma}\label{lem:sublaws}
\begin{enumerate}
\item For every calibrated model and exercise rule, $\eta_i=\mathrm{Law}(X_i;\tau\le i)$ for $i<n$ and $\beta_i=\mathrm{Law}(X_i;\tau\le i-1)$ for $i\le n$ define an element of $\Adm$, and $\E[g_\tau(X_\tau)]=\Psi(\eta,\beta)$.
\item Conversely, every $(\eta,\beta)\in\Adm$ arises in this way from a model in which $(X_i,D_i)$, with $D_i=\ind_{\{\tau\le i\}}$, is a Markov chain and the filtration is generated by the prices and exercises.
\item $U(\boldsymbol\mu)=\max_{\Adm}\Psi$. In particular, the supremum in \eqref{eq:robust} is attained.
\end{enumerate}
\end{lemma}

\begin{proof}
(i) Since $\{\tau\le i\}\in\mathfrak F_i$, conditional Jensen gives $\E[f(X_{i+1});\tau\le i]\ge\E[f(X_i);\tau\le i]$ for convex $f$ of linear growth, with equality for affine $f$. This gives (b). The same argument on $\{\tau>i\}$ gives (c), and (a) follows from nesting. The paths stopped at $i<n$ have law $\eta_i-\beta_i$, and those reaching $n$ have law $\mu_n-\beta_n$.

(ii) Choose a Borel version $\phi_i$ of the density of $\eta_i-\beta_i$ with respect to $\mu_i-\beta_i$, with values in $[0,1]$ by (a). By (b), (c) and Strassen's theorem there are martingale kernels $P^1_i,P^0_i$ with $\eta_iP^1_i=\beta_{i+1}$ and $(\mu_i-\eta_i)P^0_i=\mu_{i+1}-\beta_{i+1}$, where for a zero measure we take the identity kernel. 

Next, draw $X_1\sim\mu_1$ and put $D_0=0$. For $i<n$ set $D_i=D_{i-1}\vee\ind_{\{V_i\le\phi_i(X_i)\}}$ with a fresh independent uniform $V_i$, then draw $X_{i+1}$ from $P^{D_i}_i(X_i,\cdot)$. Set $D_n=1$ and $\mathfrak F_i=\sigma(X_1,\ldots,X_i,D_1,\ldots,D_i)$. By induction, $\mathrm{Law}(X_i;D_{i-1}=1)=\beta_i$, $\mathrm{Law}(X_i;D_{i-1}=0)=\mu_i-\beta_i$ and, for $i<n$, $\mathrm{Law}(X_i;D_i=1)=\beta_i+\phi_i(\mu_i-\beta_i)=\eta_i$. Both kernels are martingale kernels, so $\E[X_{i+1}\mid\mathfrak F_i]=X_i$, and $\tau=\min\{i:D_i=1\}$ is a stopping time.

(iii) By (i) and (ii), $U=\sup_\Adm\Psi$. Write $\eta_i=\varphi_i\mu_i$ and $\beta_i=\psi_i\mu_i$ with $0\le\psi_i\le\varphi_i\le1$ in $L^\infty(\mu_i)$ (and $0\le\psi_n\le1$). With the weak$^*$ topology these densities range over a compact convex set, metrizable since each $L^1(\mu_i)$ is separable. Conditions (b) and (c) amount to $\pair{\eta_i}{f}\le\pair{\beta_{i+1}}{f}$ and $\pair{\mu_i-\eta_i}{f}\le\pair{\mu_{i+1}-\beta_{i+1}}{f}$ for $f\in\{\pm1,\pm x\}\cup\{c_k:k\in\R\}$. These conditions are weak$^*$ closed because the functions involved are integrable against $\mu_i$ and $\mu_{i+1}$. Hence $\Adm$ is compact, and $\Psi$ is continuous on it because the $g_i$ have linear growth, and a maximizer yields an optimal model by property (ii).
\end{proof}

\subsection{Signed rewards}
For $(\eta,\beta)\in\Rel$ let $\Psi^s$ denote the reward obtained by paying $K_i-x$ at early exercise,
\[
 \Psi^s(\eta,\beta)=\sum_{i<n}\pair{\eta_i-\beta_i}{K_i-x}+\pair{\mu_n-\beta_n}{g_n}\ \le\ \Psi(\eta,\beta).
\]

\begin{lemma}\label{lem:tel}
For $(\eta,\beta)\in\Rel$,
\begin{equation}\label{eq:tel}
 \Psi^s(\eta,\beta)=P_{\mu_n}(K_n)+\sum_{i=1}^{n-1}\delta_iz_i-C_{\beta_n}(K_n).
\end{equation}
\end{lemma}
\begin{proof}
Let $M_i=\pair{\eta_i}{x}$ and $M_0=z_0=0$. By (b), $\mass{\beta_{i+1}}=z_i$ and $\pair{\beta_{i+1}}{x}=M_i$, so $\sum_{i<n}\pair{\eta_i-\beta_i}{K_i-x}=\sum_{i<n}K_i(z_i-z_{i-1})-M_{n-1}$. Since $(K_n-x)^+=K_n-x+c_{K_n}(x)$, we have $\pair{\beta_n}{g_n}=K_nz_{n-1}-M_{n-1}+C_{\beta_n}(K_n)$. Adding $P_{\mu_n}(K_n)-\pair{\beta_n}{g_n}$ and summing by parts gives \eqref{eq:tel}.
\end{proof}

For a stopping time $\sigma$ put $D_i=\ind_{\{\sigma\le i\}}$. Let $Z_\sigma=K_\sigma-X_\sigma$ if $\sigma<n$ and $Z_\sigma=g_n(X_n)$ otherwise. Pathwise,
\[
 Z_\sigma=g_n(X_n)+\sum_{i=1}^{n-1}D_i(\delta_i+X_{i+1}-X_i)-D_{n-1}c_{K_n}(X_n),
\]
since on $\{\sigma=j<n\}$ the sum is $K_j-K_n+X_n-X_j$. The trading gain $\sum_{i<n}D_i(X_{i+1}-X_i)$ has mean zero, giving \eqref{eq:tel} for exercise rules.

\begin{lemma}\label{lem:otm}
For every $(\eta,\beta)\in\Rel$ there is $(\eta',\beta')\in\Rel$ such that each new slice $\eta'_i-\beta'_i$ is the restriction of $\eta_i-\beta_i$ to $(-\infty,K_i]$ and
\[
 \Psi(\eta,\beta)\le\Psi(\eta',\beta')=\Psi^s(\eta',\beta').
\]
If $(\eta,\beta)\in\Adm$, then $(\eta',\beta')\in\Adm$. Consequently $\max_\Adm\Psi=\sup_\Adm\Psi^s$ and $\sup_\Rel\Psi=\sup_\Rel\Psi^s$.
\end{lemma}
\begin{proof}
Fix martingale kernels $P_i$ with $\eta_iP_i=\beta_{i+1}$. Let $\rho_i$ be the restriction of $\eta_i-\beta_i$ to $(K_i,\infty)$. Define $\kappa_1=\rho_1$ and $\kappa_{i}=\kappa_{i-1}P_{i-1}+\rho_i$, the removed paths and their descendants. By induction, $\kappa_{i-1}P_{i-1}\le\eta_{i-1}P_{i-1}=\beta_i$ and $\kappa_i\le\beta_i+(\eta_i-\beta_i)=\eta_i$. Put $\eta'_i=\eta_i-\kappa_i$ and $\beta'_i=\beta_i-\kappa_{i-1}P_{i-1}$ (with $\beta'_1=0$). Then $\beta'_i\le\eta'_i\le\mu_i$ because $\rho_i\le\eta_i-\beta_i$, and $\eta'_iP_i=\beta'_{i+1}$, so (a) and (b) hold. If (c) holds for $(\eta,\beta)$, then
\[
 \mu_i-\eta'_i=(\mu_i-\eta_i)+\kappa_i\ \cx\ (\mu_{i+1}-\beta_{i+1})+\kappa_iP_i=\mu_{i+1}-\beta'_{i+1},
\]
by addition of convex orders. Deferring the removed paths to maturity forfeits $\sum_{i<n}\pair{\rho_i}{g_i}=0$ and adds $\pair{\kappa_{n-1}P_{n-1}}{g_n}\ge0$. On the retained slices $g_i=K_i-x$.
\end{proof}

\section{The extremal model}\label{sec:primal}
\subsection{Lowest slices, trimming and shadows}
For a measure $\rho$ and $0\le a\le\mass\rho$, let $L_a(\rho)$ be the image of Lebesgue measure on $(0,a)$ under the quantile function $u\mapsto\inf\{x:\rho((-\infty,x])\ge u\}$. It is the lowest submeasure of $\rho$ of mass $a$. An atom at the cutoff is split in the required proportion.

\begin{lemma}\label{lem:slices}
Let $\rho$ be a measure and $0\le a\le\mass\rho$.
\begin{enumerate}
\item If $\xi\le\rho$ and $\mass\xi=a$, then $C_\xi\ge C_{L_a(\rho)}$.
\item The highest submeasure $\rho-L_{\mass\rho-a}(\rho)$ of mass $a$ has call function
\begin{equation}\label{eq:highest}
 C_{\rho-L_{\mass\rho-a}(\rho)}(k)=\inf_{u\ge k}\{C_\rho(u)+a(u-k)\}.
\end{equation}
\end{enumerate}
\end{lemma}
\begin{proof}
(i) For every $t$, $\xi((t,\infty))=a-\xi((-\infty,t])\ge a-\rho((-\infty,t])$, and the right side, if positive, is $L_a(\rho)((t,\infty))$. Integrate $C_\xi(k)=\int_k^\infty\xi((t,\infty))\,dt$.

(ii) For $u\ge k$, $c_k\le c_u+(u-k)$, so every submeasure of $\rho$ of mass $a$ has call at $k$ at most $C_\rho(u)+a(u-k)$. For $a=0$ both sides of \eqref{eq:highest} vanish, the infimum being approached as $u\to\infty$. For $a=\mass\rho>0$, equality holds at $u=k$. Otherwise, for $0<a<\mass\rho$, let $H=\rho-L_{\mass\rho-a}(\rho)$ and $q=\inf\operatorname{supp}H$. Then $H$ agrees with $\rho$ on $(q,\infty)$, vanishes on $(-\infty,q)$, and may carry part of an atom of $\rho$ at $q$. If $k\ge q$, then $C_H(k)=C_\rho(k)$, which is the bound at $u=k$. If $k<q$, all mass of $H$ lies at or above $q$, so $C_H(k)=C_H(q)+a(q-k)=C_\rho(q)+a(q-k)$, which is the bound at $u=q$.
\end{proof}

For a probability measure $\nu$ and $z\in[0,1]$ define the \emph{trimming map} on functions $f\colon\R\to\R$ by
\begin{equation}\label{eq:trim}
 \Top_{\nu,z}f(k)=\sup_{u\ge k}\{C_\nu(k)-C_\nu(u)+f(u)-(1-z)(u-k)\}.
\end{equation}
It is nondecreasing in $f$ for the pointwise order.

\begin{corollary}\label{cor:trim}
If $\lambda\le\nu$ and $\mass\lambda\le z\le1$, then $C_{\lambda+L_{z-\mass\lambda}(\nu-\lambda)}=\Top_{\nu,z}C_\lambda$, and $C_{\lambda+\xi}\ge\Top_{\nu,z}C_\lambda$ for every $\xi\le\nu-\lambda$ of mass $z-\mass\lambda$.
\end{corollary}
\begin{proof}
Apply Lemma~\ref{lem:slices}(ii) to $\rho=\nu-\lambda$ and $a=1-z$. The measure $\lambda+L_{z-\mass\lambda}(\nu-\lambda)$ is $\nu$ minus the highest submeasure of $\rho$ of mass $1-z$, whose call is $\inf_{u\ge k}\{C_\nu(u)-C_\lambda(u)+(1-z)(u-k)\}$. The inequality is Lemma~\ref{lem:slices}(i).
\end{proof}

Let $\eta\le\mu$ and $\mu\cx\nu$ be finite measures, with $\mu,\nu$ probabilities. The \emph{shadow} $S^\nu(\eta)$ is the least element in convex order of $\{\xi\le\nu:\eta\cx\xi\}$. Its existence and uniqueness and its associativity are due to \cite{BJ16}, and its potential representation to \cite{BHN}. Write $\co f$ for the greatest convex minorant on $\R$ and define the \emph{shadow map}
\begin{equation}\label{eq:shadow}
 \Gop_\nu f=C_\nu-\co(C_\nu-f).
\end{equation}

\begin{lemma}\label{lem:shadow}
Let $\eta\le\mu\cx\nu$ as above. Then
\begin{enumerate}
\item $\eta\cx S^\nu(\eta)$ and $\mu-\eta\cx\nu-S^\nu(\eta)$.
\item $C_{S^\nu(\eta)}=\Gop_\nu C_\eta$.
\item $\Gop_\nu$ is nondecreasing for the pointwise order, also on call functions of measures with different means.
\end{enumerate}
\end{lemma}
\begin{proof}
(i) Associativity gives $\nu=S^\nu(\mu)=S^\nu(\eta)+S^{\nu-S^\nu(\eta)}(\mu-\eta)$, and $\mu-\eta$ is dominated in convex order by its own shadow. (ii) For submeasures $\eta\le\mu\cx\nu$, the shadow potential formula of \cite{BHN} in put coordinates is $P_{S^\nu(\eta)}=P_\nu-\co(P_\nu-P_\eta)$. By put--call parity, $C_\lambda-P_\lambda$ is the affine function $k\mapsto\pair{\lambda}{x}-k\mass\lambda$, which is the same for $\eta$ and $S^\nu(\eta)$. Since $\co$ commutes with the addition of affine functions, the call form \eqref{eq:shadow} follows. (iii) The map $f\mapsto\co(C_\nu-f)$ is nonincreasing.
\end{proof}

\subsection{The forward recursion and minimality}
Let $\Zset=\{z\in\R^{n-1}:0\le z_1\le\cdots\le z_{n-1}\le1\}$ denote the set of cumulative exercise probabilities, with the convention $z_0=0$. Given $z\in\Zset$, we define two sequences of submeasures recursively by
\begin{equation}\label{eq:primalrec}
 \beta^z_1=0,\qquad
 \eta^z_i=\beta^z_i+L_{z_i-z_{i-1}}(\mu_i-\beta^z_i),\qquad
 \beta^z_{i+1}=S^{\mu_{i+1}}(\eta^z_i),\quad 1\le i<n.
\end{equation}
Since $\beta^z_i\le\mu_i$ and $\mass{\beta^z_i}=z_{i-1}$ at each step, this recursion is well defined, and Lemma~\ref{lem:shadow}(i) ensures that $(\eta^z,\beta^z)\in\Adm$. Financially, $\beta^z_i$ represents the stock price law on paths exercised strictly before date~$i$, whereas $\eta^z_i$ incorporates the paths exercised at date~$i$ as well.

Crucially, both operations in \eqref{eq:primalrec} preserve the call-price order, even when the submeasures being compared have different means. This monotonicity yields the simultaneous minimality of $(\eta^z,\beta^z)$ across all dates:

\begin{theorem}\label{thm:A}
Let $z\in\Zset$ and let $(\eta,\beta)\in\Rel$ satisfy $\mass{\eta_i}=z_i$ for $1\le i<n$. Then, at every strike,
\[
 C_{\eta^z_i}\le C_{\eta_i}\quad(i<n),\qquad C_{\beta^z_i}\le C_{\beta_i}\quad(i\le n).
\]
Equivalently, $\eta^z_i\icx\eta_i$ and $\beta^z_i\icx\beta_i$ hold simultaneously at all dates.
\end{theorem}
\begin{proof}
Both $\beta_1$ and $\beta^z_1$ vanish. Suppose $C_{\beta^z_i}\le C_{\beta_i}$. Both submeasures are dominated by $\mu_i$. The new slice $\eta_i-\beta_i$ is a submeasure of $\mu_i-\beta_i$ of mass $z_i-z_{i-1}$. Corollary~\ref{cor:trim} and the monotonicity of $\Top_{\mu_i,z_i}$ give
\[
 C_{\eta_i}\ \ge\ \Top_{\mu_i,z_i}C_{\beta_i}\ \ge\ \Top_{\mu_i,z_i}C_{\beta^z_i}=C_{\eta^z_i}.
\]
By (b) and (a), $\beta_{i+1}$ belongs to $\{\xi\le\mu_{i+1}:\eta_i\cx\xi\}$, so $S^{\mu_{i+1}}(\eta_i)\cx\beta_{i+1}$. With Lemma~\ref{lem:shadow},
\[
 C_{\beta_{i+1}}\ \ge\ \Gop_{\mu_{i+1}}C_{\eta_i}\ \ge\ \Gop_{\mu_{i+1}}C_{\eta^z_i}=C_{\beta^z_{i+1}}.
\]
Equal masses turn the call inequalities into increasing convex order.
\end{proof}

The comparison holds even after omitting (c), while the minimizing recursion satisfies (c) by shadow associativity.

\subsection{The price}
For $z\in\Zset$ let
\begin{equation}\label{eq:vz}
 V(z)=P_{\mu_n}(K_n)+\sum_{i=1}^{n-1}\delta_iz_i-C_{\beta^z_n}(K_n).
\end{equation}

We obtain the following sharp upper price result:

\begin{theorem}\label{thm:price}
Under Assumption~\ref{ass:marginals} the following statements hold.
\begin{enumerate}
\item $V(z)=\max\{\Psi^s(\eta,\beta):(\eta,\beta)\in\Rel,\ \mass{\eta_i}=z_i\}$, attained by $(\eta^z,\beta^z)\in\Adm$.
\item $V$ is concave and continuous on $\Zset$.
\item $U(\boldsymbol\mu)=\max_{\Zset}V=\max_\Adm\Psi=\sup_\Rel\Psi$.
\item If $z^*$ maximizes $V$, then the model of Lemma~\ref{lem:sublaws}(ii) built from $(\eta^{z^*},\beta^{z^*})$ attains $U(\boldsymbol\mu)$ for the original puts.
\end{enumerate}
For $n=3$, (iii) is \eqref{eq:headline} with $(p,q)=(z_1,z_2)$.
\end{theorem}
\begin{proof}
(i) By Lemma~\ref{lem:tel} and Theorem~\ref{thm:A}, every element of $\Rel$ with masses $z$ has $\Psi^s\le V(z)$, with equality at $(\eta^z,\beta^z)$.

(ii) Mixing two maximizing tuples in $\Adm$ mixes their mass vectors and their signed rewards. This gives concavity by (i). The image of $\Adm$ under $(\eta,\beta)\mapsto(z,\Psi^s)$ is compact by Lemma~\ref{lem:sublaws}(iii), so its upper boundary $V$ is upper semicontinuous. A finite concave function on a polytope is lower semicontinuous \cite[Theorem~10.2]{Rockafellar}.

(iii) Lemma~\ref{lem:otm} may change $z$. After optimization over all masses it gives $\sup_\Adm\Psi=\sup_\Adm\Psi^s$ and $\sup_\Rel\Psi=\sup_\Rel\Psi^s$. By (i) and (ii) both signed suprema equal $\max_\Zset V$. Apply Lemma~\ref{lem:sublaws}(iii).

(iv) $U\ge\Psi(\eta^{z^*},\beta^{z^*})\ge\Psi^s(\eta^{z^*},\beta^{z^*})=V(z^*)=U$. Equality also implies that every early exercise slice is supported on $(-\infty,K_i]$, since the difference between the two objectives is the sum of the integrals of $(x-K_i)^+$ over these slices.
\end{proof}

If $K_1\le\cdots\le K_n$, then all $\delta_i\le0$, and \eqref{eq:vz} gives $V(z)\le V(0)=P_{\mu_n}(K_n)$. There is no early-exercise premium in this case.

\begin{corollary}\label{cor:canonical}
If $\mu_1,\dots,\mu_{n-1}$ have no atoms, a model with the natural filtration of $X$ attains $U(\boldsymbol\mu)$.
\end{corollary}
\begin{proof}
The surviving law $\mu_i-\beta^{z^*}_i$ is dominated by the atomless $\mu_i$, so its lowest slice is its restriction to $(-\infty,t_i]$ for some $t_i\in[-\infty,\infty]$. In the model of Lemma~\ref{lem:sublaws}(ii) the density $\phi_i$ is then an indicator, and $D_i=D_{i-1}\vee\ind_{\{X_i\le t_i\}}$ is a function of the price history. The process remains a martingale in its natural filtration by the tower property, and $\tau$ is a stopping time of it.
\end{proof}

The augmented pair $(X_i,D_i)$ is Markov, but $X$ need not be Markov in its own filtration, since the next-price kernel can depend on the earlier exercise status. Example~\ref{ex:atomic} shows that the atomless assumption cannot be dropped.

\begin{remark}\label{rem:general-objective}
At fixed $z$ the recursion maximizes any objective $\ell(z)-\sum_i\pair{\eta_i}{\varphi_i}-\sum_i\pair{\beta_i}{\psi_i}$ with nondecreasing convex $\varphi_i,\psi_i$ of linear growth. For instance, replace the terminal put by a nonnegative convex payoff $G$ of linear growth with $G'_+\ge-1$. In \eqref{eq:vz} replace $P_{\mu_n}(K_n)$ by $\pair{\mu_n}{G}$ and $C_{\beta^z_n}(K_n)$ by $\pair{\beta^z_n}{G-(K_n-x)}$, then maximize again over $z$. The penalty integrand is nondecreasing and convex, and $G\ge0$ permits the deferral in Lemma~\ref{lem:otm}.
\end{remark}

\subsection{Left-curtain couplings}
For atomless $\mu$, the left-curtain coupling $\pi^{\lc}$ of $\mu\cx\nu$ is the martingale coupling that transports $\mu|_{(-\infty,t]}$ to $S^\nu(\mu|_{(-\infty,t]})$ for every $t$ \cite{BJ16}.

\begin{proposition}\label{prop:lc}
Let $\mu_1,\dots,\mu_{n-1}$ be atomless, and suppose a maximizer $z^*$ of $V$ satisfies $\eta^{z^*}_i=L_{z^*_i}(\mu_i)$ for all $i<n$. Let $t_i\in[-\infty,\infty]$ satisfy $\mu_i((-\infty,t_i])=z^*_i$. Then the Markov chain whose transitions are the successive left-curtain couplings, together with the rule $\tau=\min\{i<n:X_i\le t_i\}\wedge n$, attains $U(\boldsymbol\mu)$. For $n=2$ the hypothesis always holds.
\end{proposition}
\begin{proof}
We show by induction that $\{\tau\le i\}=\{X_i\le t_i\}$ almost surely and $\mathrm{Law}(X_i;\tau\le i)=\eta^{z^*}_i$. For $i=1$ this is the definition. Assume it for $i-1$. By the left-curtain property, $\mathrm{Law}(X_i;X_{i-1}\le t_{i-1})=S^{\mu_i}(\mu_{i-1}|_{(-\infty,t_{i-1}]})=\beta^{z^*}_i$. By hypothesis $\beta^{z^*}_i\le\eta^{z^*}_i=\mu_i|_{(-\infty,t_i]}$, so the paths exercised before $i$ satisfy $X_i\le t_i$ almost surely, and
\[
 \mathrm{Law}(X_i;\tau\le i)=\beta^{z^*}_i+(\mu_i-\beta^{z^*}_i)|_{(-\infty,t_i]}=\mu_i|_{(-\infty,t_i]}=\eta^{z^*}_i.
\]
The final left-curtain transition gives $\mathrm{Law}(X_n;\tau\le n-1)=S^{\mu_n}(\eta^{z^*}_{n-1})=\beta^{z^*}_n$. Hence the rule reproduces the greedy sublaws and attains $V(z^*)=U$ by Theorem~\ref{thm:price}. For $n=2$, $\eta^z_1=L_{z_1}(\mu_1)$ for every $z$.
\end{proof}

For two dates this recovers the threshold rule of \cite{HN19}. With atoms the lifted coupling of \cite{HNAtoms} permits a split at the cutoff. With three or more dates, the second decision may leave survivors below the first shadow. Examples~\ref{ex:uniform} and~\ref{ex:mixing} illustrate the effect on successive left-curtain couplings.

\subsection{Proportional dividends}
With deterministic rates and proportional dividends, write $\tilde S$ for the discounted stock and $F^P(t)>0$ for its prepaid forward price. Then $X_t=\tilde S_t/F^P(t)$ is a martingale, and a put of nominal strike $K$ pays
\[
 B(t_i)(K-S_{t_i})^+=\alpha_i(K_i-X_{t_i})^+,\qquad \alpha_i=F^P(t_i),\quad K_i=B(t_i)K/F^P(t_i).
\]
Here $B(t)=\exp(-\int_0^t r(s)\,ds)$. The holdings below are in units of $X$, the normalized stock with dividends reinvested. Nonnegative dividend yields make $\alpha_i$ nonincreasing. The recursion \eqref{eq:primalrec} is unchanged, but the maximizing exercise masses can change.

\begin{theorem}\label{thm:dividends}
Let $g_i(x)=\alpha_i(K_i-x)^+$ with $\alpha_1\ge\cdots\ge\alpha_n>0$ and real $K_i$. Then $U(\boldsymbol\mu)=\max_\Zset V^\alpha$, where
\[
 V^\alpha(z)=\alpha_nP_{\mu_n}(K_n)+\sum_{i<n}(\alpha_iK_i-\alpha_{i+1}K_{i+1})z_i-\sum_{i<n}(\alpha_i-\alpha_{i+1})\pair{\eta^z_i}{x}-\alpha_nC_{\beta^z_n}(K_n)
\]
is concave and continuous, and the greedy model at a maximizer attains $U(\boldsymbol\mu)$.
\end{theorem}
\begin{proof}
Lemmas~\ref{lem:sublaws} and~\ref{lem:otm} apply with early signed rewards $\alpha_i(K_i-x)$. As in Lemma~\ref{lem:tel},
\[
 \Psi^s=\alpha_nP_{\mu_n}(K_n)+\sum_{i<n}\alpha_iK_i(z_i-z_{i-1})-\alpha_nK_nz_{n-1}-\sum_{i<n}\alpha_i(M_i-M_{i-1})+\alpha_nM_{n-1}-\alpha_nC_{\beta_n}(K_n),
\]
with $M_i=\pair{\eta_i}{x}$. Summation by parts gives the displayed coefficients of $z_i$ and a penalty $\sum_{i<n}(\alpha_i-\alpha_{i+1})M_i$. Since $x\mapsto x$ is nondecreasing and convex, Theorem~\ref{thm:A} minimizes every $M_i$ and the terminal call simultaneously. The penalty weights are nonnegative, so the proof of Theorem~\ref{thm:price} applies.
\end{proof}

For increasing weights the coefficients of the mean terms can become positive. The lowest-survivor rule can then fail, even though the relaxation and the convex-function hedge remain exact (Theorems~\ref{thm:relax} and~\ref{thm:B}).

\begin{example}\label{ex:increasing}
Let $n=3$, $\mu_i=(\delta_1+\delta_2)/2$ for all $i$, $\alpha=(1,3/2,2)$ and $K=(5/2,2,2)$. Every calibrated stock martingale is constant in time. At $X=1$ the three rewards are $(3/2,3/2,2)$. At $X=2$ they are $(1/2,0,0)$. Thus $U=5/4$, attained by exercising at the first date when $X=2$ and at maturity otherwise. Shadows are identities for these equal marginals. If the lowest-survivor recursion exercises mass $p\le1/2$ at date one, it loses $p/2$ from the maturity value $1$, and exercising further at date two cannot increase that value. If $p>1/2$, the early loss from the entire lower atom is $1/4$, and the gain from the upper atom is at most $(p-1/2)/2\le1/4$. Hence even with the original nonnegative rewards the best lowest-survivor value is $1$, strictly below $U$.
\end{example}

\section{Exact duality}\label{sec:dual}
\subsection{Exactness of the relaxation for convex payoffs}
In this subsection and in the hedge family below, $g_i$ may be arbitrary Borel functions of linear growth unless otherwise specified. The sublaw representation and its compactness proof continue to hold for these payoffs.

\begin{theorem}\label{thm:relax}
Under Assumption~\ref{ass:marginals}, if $g_2,\ldots,g_n$ are convex, then $\max_\Adm\Psi=\max_\Rel\Psi$, also when both problems are restricted to the same $z\in\Zset$. In either case there is an optimal tuple with $\beta_{i+1}=S^{\mu_{i+1}}(\eta_i)$ at every transition.
\end{theorem}
\begin{proof}
For $\beta\le\mu_i$, define $W_i(\beta)$ as the maximum of the tail payoff
$\sum_{j=i}^{n-1}\pair{\eta_j-\beta_j}{g_j}+\pair{\mu_n-\beta_n}{g_n}$ over continuations satisfying (a)--(b) from date $i$, with $\beta_i=\beta$ in place of the initial condition $\beta_1=0$. Taking shadows without further early exercise gives a feasible tail. Compactness and attainment follow as in Lemma~\ref{lem:sublaws}(iii). Thus $W_n(\beta)=\pair{\mu_n-\beta}{g_n}$ and, by splitting the tail at its first transition, for $i<n$,
\[
 W_i(\beta)=\max_{\substack{\beta\le\eta\le\mu_i,\ \gamma\le\mu_{i+1}\\\eta\cx\gamma}}
 \{\pair{\eta-\beta}{g_i}+W_{i+1}(\gamma)\}.
\]

For $i\ge2$, we claim that $W_i(\beta^a)\ge W_i(\beta^b)$ whenever $\beta^a\cx\beta^b$ and both are dominated by $\mu_i$. At maturity this is just convexity of $g_n$. For $i<n$, the complementary measures $\lambda^b=\mu_i-\beta^b$ and $\lambda^a=\mu_i-\beta^a$ satisfy $\lambda^b\cx\lambda^a$. Let $Q$ be a martingale kernel from $\lambda^b$ to $\lambda^a$ (use the identity in the zero-mass case). Given a feasible pair $(\eta^b,\gamma)$ at state $\beta^b$, define
\[
 \xi^b=\eta^b-\beta^b,\qquad \xi^a=\xi^b Q,\qquad \eta^a=\beta^a+\xi^a.
\]
Then $\xi^a\le\lambda^a$ and $\xi^b\cx\xi^a$, so $\pair{\xi^a}{g_i}\ge\pair{\xi^b}{g_i}$. Also $(\mu_i-\eta^b)Q=\mu_i-\eta^a$, whence $\mu_i-\eta^b\cx\mu_i-\eta^a$, or equivalently $\eta^a\cx\eta^b$. Thus $\eta^a\cx\gamma$ and we may keep the entire continuation from $\gamma$. This proves the claim.

Among the destinations $\gamma$ of any $\eta_i$, its shadow is least in convex order. By the claim at $i+1$ we may choose this shadow at each step, starting at $\beta_1=0$. Lemma~\ref{lem:shadow}(i) then gives (c). For prescribed $z$, restrict $W_i$ to incoming mass $z_{i-1}$ and impose the remaining masses in its definition. The recursion \eqref{eq:primalrec} started at any such $\beta$ gives a feasible tail. The comparison still applies since $\mass{\xi^a}=\mass{\xi^b}$ and all later decisions are unchanged.
\end{proof}

It remains to decide which paths exercise at the current date. For puts the signed reward leads to the lowest slice in Theorem~\ref{thm:A}.

\subsection{A family of superhedges}
Let $\Lip$ be the set of tuples $F=(F_1,\dots,F_{n-1})$ of convex Lipschitz functions on $\R$. For $F\in\Lip$ define the static legs
\begin{equation}\label{eq:H}
 H^F_1=(g_1-F_1)^+,\qquad H^F_i=\max\{0,\,F_{i-1}-F_i,\,g_i-F_i\}\ \ (1<i<n),\qquad H^F_n=\max\{g_n,F_{n-1}\},
\end{equation}
their cost $\Pi(F)=\sum_{i=1}^n\pair{\mu_i}{H^F_i}$, and the stock holding $-d_iF_i'(x_i)$ over $(i,i+1]$, where $F_i'$ is the right derivative.

\begin{lemma}\label{lem:superhedge}
For every $F\in\Lip$ and all Borel payoffs $g_i$ of linear growth, these legs and holdings form a semi-static superhedge. Hence $U(\boldsymbol\mu)\le\Pi(F)$.
\end{lemma}
\begin{proof}
If no early exercise occurs, all holdings vanish and $\sum_iH^F_i(x_i)\ge H^F_n(x_n)\ge g_n(x_n)$. If exercise occurs at $j<n$, then $H^F_i\ge0$ for $i<j$, $H^F_j\ge g_j-F_j$, $H^F_i\ge F_{i-1}-F_i$ for $j<i<n$, and $H^F_n\ge F_{n-1}$. Hence
\[
 \sum_iH^F_i(x_i)-\sum_{i\ge j}F_i'(x_i)\dxi\ \ge\ g_j(x_j)+\sum_{i=j}^{n-1}\bigl[F_i(x_{i+1})-F_i(x_i)-F_i'(x_i)\dxi\bigr]\ \ge\ g_j(x_j)
\]
by convexity, where $\dxi=x_{i+1}-x_i$.
\end{proof}

For $n=2$ this gives the put hedge of \cite{HN19}. For convex continuation rewards the reduction to a convex majorant with no stock position before exercise appears in \cite[Proposition~2.12]{HN25}.

\subsection{The exact dual}
For weighted puts $g_i(x)=\alpha_i(K_i-x)^+$, $\alpha_i>0$, put $L=\max_i\alpha_i$. Let $\Chain\subseteq\Lip$ be the set of \emph{put-like chains}. Each $F_i$ is convex and nonincreasing with slopes in $[-L,0]$, and
\[
 F_{i-1}\ge F_i\vee g_i\quad(2\le i\le n-1),\qquad F_{n-1}\ge g_n.
\]
For $F\in\Chain$ the legs \eqref{eq:H} simplify to $H^F_1=(g_1-F_1)^+$, $H^F_i=F_{i-1}-F_i$ for $1<i<n$, and $H^F_n=F_{n-1}$, and
\begin{equation}\label{eq:chain-cost}
 \Pi(F)=\pair{\mu_1}{g_1\vee F_1}+\sum_{i=1}^{n-1}\pair{\mu_{i+1}-\mu_i}{F_i}.
\end{equation}

\begin{theorem}\label{thm:B}
Under Assumption~\ref{ass:marginals}, with $g_i(x)=\alpha_i(K_i-x)^+$, arbitrary positive weights $\alpha_i$ and arbitrary real strikes,
\[
 U(\boldsymbol\mu)=\min_{F\in\Lip}\Pi(F)=\min_{F\in\Chain}\Bigl\{\pair{\mu_1}{g_1\vee F_1}+\sum_{i=1}^{n-1}\pair{\mu_{i+1}-\mu_i}{F_i}\Bigr\}.
\]
A single chain attains both minima. Its stock position $-D_i F_i'(X_i)$ lies in $[0,L]$ and vanishes until exercise.
\end{theorem}

\begin{lemma}\label{lem:lagrange}
The Lagrangian identity $\inf_{F\in\Lip}\Pi(F)=\max_{\Rel}\Psi$ holds.
\end{lemma}
\begin{proof}
Represent elements of $\Rel$ through densities as in the proof of Lemma~\ref{lem:sublaws}(iii). Let $\mathcal K$ be the weak$^*$ compact convex set of densities satisfying (a), and set
\[
 \mathcal L\bigl((\eta,\beta),F\bigr)=\Psi(\eta,\beta)+\sum_{i<n}\pair{\beta_{i+1}-\eta_i}{F_i},\qquad (\eta,\beta)\in\mathcal K,\ F\in\Lip.
\]
The function $\mathcal L$ is affine in each argument and weak$^*$ continuous in the first, because $g_i$ and $F_i$ have linear growth. Since $\mathcal K$ and $\Lip$ are convex and $\mathcal K$ is compact Hausdorff, Ky Fan's minimax theorem \cite{Fan53} gives
\[
 \max_{\mathcal K}\inf_{\Lip}\mathcal L=\inf_{\Lip}\max_{\mathcal K}\mathcal L.
\]
Since $\Lip$ is a cone containing $\pm1$, $\pm x$ and all calls, $\inf_F\pair{\beta_{i+1}-\eta_i}{F_i}$ is $0$ if $\eta_i\cx\beta_{i+1}$ and $-\infty$ otherwise. Hence the left side is $\max_\Rel\Psi$. On the right, grouping the terms of $\mathcal L$ by date gives
\[
 \pair{\eta_1}{g_1-F_1}+\sum_{1<i<n}\Bigl[\pair{\eta_i}{g_i-F_i}+\pair{\beta_i}{F_{i-1}-g_i}\Bigr]+\pair{\mu_n}{g_n}+\pair{\beta_n}{F_{n-1}-g_n}.
\]
At an intermediate date the density pair $(d\eta_i/d\mu_i,d\beta_i/d\mu_i)$ lies in the triangle with vertices $(0,0),(1,0),(1,1)$. Their contributions are $0,g_i-F_i,F_{i-1}-F_i$. Choosing the first maximizing vertex pointwise is measurable. At the two endpoints the maxima are $(g_1-F_1)^+$ and $\max\{g_n,F_{n-1}\}$. This gives \eqref{eq:H} and hence $\inf_\Lip\Pi$.
\end{proof}

\begin{corollary}\label{cor:convex-dual}
Under the hypotheses of Theorem~\ref{thm:relax}, $U(\boldsymbol\mu)=\inf_{F\in\Lip}\Pi(F)$. With the static payoffs of Definition~\ref{def:hedge}, restricting stock trading to paths already exercised leaves the superhedging infimum unchanged.
\end{corollary}
\begin{proof}
Combine Lemmas~\ref{lem:sublaws}, \ref{lem:superhedge} and~\ref{lem:lagrange} with Theorem~\ref{thm:relax}.
\end{proof}

\begin{lemma}\label{lem:normal}
For the weighted puts of Theorem~\ref{thm:B}, each $F\in\Lip$ admits $\bar F\in\Chain$ with $\Pi(\bar F)\le\Pi(F)$.
\end{lemma}
\begin{proof}
First, the backward maxima: replace $F_{n-1}$ by $F_{n-1}\vee g_n$, then $F_{i-1}$ by $F_{i-1}\vee F_i\vee g_i$ for $i=n-1,\dots,2$, using the updated $F_i$. In \eqref{eq:H} each replacement leaves $H_i$ unchanged and can only lower $H_{i-1}$. This gives the chain inequalities, in particular $F_i\ge g_n\ge0$, so \eqref{eq:chain-cost} applies.

For the running minima, replace each $F_i$ by $\hat F_i(x)=\inf_{y\le x}F_i(y)$. This leaves a nonincreasing $F_i$ unchanged. Otherwise $F_i$ tends to infinity on both tails by convexity and the bound $F_i\ge g_n$. Its running minimum agrees with $F_i$ to the left of a minimizer and is constant to its right. Thus $\hat F_i$ is convex and nonincreasing and $F_i-\hat F_i$ is convex. The operation preserves order and fixes the $g_i$, so the chain inequalities persist. In \eqref{eq:chain-cost} the first term cannot increase, and $\pair{\mu_{i+1}-\mu_i}{F_i-\hat F_i}\ge0$ by convex order.

Lastly, for the lower slope bound set $\bar F_i(x)=\inf_{y\ge x}\{\hat F_i(y)+L(y-x)\}$. If $\hat F_i$ has slopes at least $-L$, it is unchanged. Otherwise $h(y)=\hat F_i(y)+Ly$ has negative slope somewhere and tends to infinity as $y\to\infty$, so it has a minimizer. The operation extends $\hat F_i$ linearly with slope $-L$ to the left of a minimizer of $h$. Hence $\bar F_i$ is convex with slopes in $[-L,0]$, and $\hat F_i-\bar F_i$ is convex. Again the operation preserves order and fixes the $L$-Lipschitz puts. The same convex order argument bounds the cost.
\end{proof}

\begin{proof}[Proof of Theorem~\ref{thm:B}]
Lemma~\ref{lem:superhedge} gives $U\le\inf_\Lip\Pi$. Lemma~\ref{lem:lagrange} and Theorem~\ref{thm:relax} give $\inf_\Lip\Pi=\max_\Rel\Psi=U$, and by Lemma~\ref{lem:normal} the infimum may be taken over $\Chain$. Let $F^m\in\Chain$ with $\Pi(F^m)\to U$. By \eqref{eq:chain-cost} and convex order, $\Pi(F)\ge\pair{\mu_1}{F_1}\ge F_1(0)-L\pair{\mu_1}{x^+}$, because $F_1(x)\ge F_1(0)-Lx^+$. Hence $F^m_1(0)$ is bounded, and
\[
 0\le F^m_i(x)\le F^m_1(x)\le F^m_1(0)+Lx^-\quad\text{for all }i,\ m,\ x.
\]
The $F^m_i$ are $L$-Lipschitz and locally bounded. By Arzel\`a--Ascoli and a diagonal argument, a subsequence converges locally uniformly to some $F^*$, which lies in $\Chain$ because all defining conditions are closed. The integrands in \eqref{eq:chain-cost} are dominated by a multiple of $1+\lvert x\rvert$, so dominated convergence gives $\Pi(F^*)=U$. For $F\in\Chain$ the holdings $-F_i'$ lie in $[0,L]$.
\end{proof}

Dual attainment can fail in martingale transport \cite{BLO19}. Here normalization gives the common Lipschitz bound needed for compactness.

\subsection{Structure of optimal hedges}
\begin{proposition}\label{prop:slack}
Suppose $F\in\Lip$ and $(\eta,\beta)\in\Rel$ satisfy $\Pi(F)=\Psi(\eta,\beta)=U$.
\begin{enumerate}
\item $\pair{\eta_i}{F_i}=\pair{\beta_{i+1}}{F_i}$. Hence, for every martingale kernel $P_i$ with $\eta_iP_i=\beta_{i+1}$, $F_i$ is affine on the closed convex hull of $\{x\}\cup\operatorname{supp}P_i(x,\cdot)$ for $\eta_i$-almost every $x$.
\item $\eta_1$ is concentrated on $\{g_1\ge F_1\}$ and $\mu_1-\eta_1$ on $\{g_1\le F_1\}$. For $1<i<n$, $\beta_i$, $\eta_i-\beta_i$ and $\mu_i-\eta_i$ are concentrated on the sets where $H^F_i$ equals $F_{i-1}-F_i$, $g_i-F_i$ and $0$, respectively. Finally, $\beta_n$ is concentrated on $\{F_{n-1}\ge g_n\}$ and $\mu_n-\beta_n$ on $\{g_n\ge F_{n-1}\}$.
\end{enumerate}
\end{proposition}
\begin{proof}
We have $U=\Psi\le\mathcal L((\eta,\beta),F)\le\max_{\mathcal K}\mathcal L(\cdot,F)=\Pi(F)=U$. The first inequality follows from the nonnegative terms $\pair{\beta_{i+1}-\eta_i}{F_i}$, which must therefore vanish. Writing such a term as $\iint[F_i(y)-F_i(x)-F_i'(x)(y-x)]\,P_i(x,dy)\,\eta_i(dx)$ gives (i). Equality in the second inequality is the pointwise maximality (ii).
\end{proof}

\begin{example}]\label{ex:general}
Let $\mu_1=\mu_2$ be uniform on $\{-1,0,1\}$ and $g_1=\tfrac12\ind_{\{0\}}$, $g_2=\ind_{\{0\}}$. The only martingale coupling is the identity, so $U=1/3$. A hedge of this cost holds $H_1(x)=\ind_{\{|x|\ne1\}}$, $H_2(y)=(|y|-1)^+$ and, only on continuation from $x=\pm1$, $-x$ shares. Indeed $1-xy+(|y|-1)^+\ge\ind_{\{y=0\}}$ for $x=\pm1$.

If trading must wait for exercise, the minimum is $1/2$. To see this, exercise at $0$ and send that mass equally to $\pm1$. Couple the remaining marginals arbitrarily. This law violates (c), but every allowed trading gain still has mean zero since the exercised mass moves as a martingale. The pathwise inequality therefore forces cost at least $1/6+1/3=1/2$, attained by $F_1=0$ in \eqref{eq:H}.
\end{example}

\section{A linear program on a strike grid}\label{sec:smile-grid}
Let $k_0<\dots<k_J$ be a common grid with $I=[k_0,k_J]$ containing the marginal supports. Write $h_j=k_{j+1}-k_j$ and $h=\max_jh_j$. We first price laws supported on the grid, taking $K_n=k_{j_*}$ for the moment.

For a function $f$ on $I$ and $a\ge0$ write
\[
 \Theta_af(k)=\min_{k\le y\le k_J}\{f(y)+a(y-k)\}
\]
and let $\co_If$ be its greatest convex minorant on $I$. At $z\in\Zset$ let $C_i=C_{\mu_i}$ and let $G_i=C_{\mu_i-\beta^z_i}$ be the call curve of the surviving population before decision $i$. By Lemma~\ref{lem:slices}(ii), $\Theta_{1-z_i}G_i$ is the call curve of the survivors after decision $i$. By \eqref{eq:shadow}, whose convex minorant may be computed on $I$ (Appendix~\ref{app:trees}), we have $G_1=C_1$ and
\[
 G_{i+1}=\co_I\bigl(C_{i+1}-C_i+\Theta_{1-z_i}G_i\bigr),\qquad 1\le i<n .
\]
By put--call parity, \eqref{eq:vz} becomes
\begin{equation}\label{eq:grid-objective}
 V(z)=K_n-m+\sum_{i=1}^{n-1}\delta_iz_i+G_n(K_n).
\end{equation}
Under dividends, Theorem~\ref{thm:dividends} gives instead
\begin{multline*}
 V^\alpha(z)=\alpha_n\bigl(K_n-m+G_n(K_n)\bigr)+\sum_{i<n}(\alpha_iK_i-\alpha_{i+1}K_{i+1})z_i\\
 -\sum_{i<n}(\alpha_i-\alpha_{i+1})\bigl(m-\Theta_{1-z_i}G_i(k_0)-k_0(1-z_i)\bigr),
\end{multline*}
because $\Theta_{1-z_i}G_i$ is the call curve of $\mu_i-\eta^z_i$, so that $\pair{\eta^z_i}{x}=m-\Theta_{1-z_i}G_i(k_0)-k_0(1-z_i)$.

\begin{proposition}\label{prop:grid-lp}
For grid-supported marginals in convex order and weights $\alpha_1\ge\cdots\ge\alpha_n>0$, the upper put price is the value of a linear program with $O(nJ)$ variables, constraints and nonzero matrix entries.
\end{proposition}
\begin{proof}
Put $c_{i,j}=C_i(k_j)$ and $g_{1,j}=c_{1,j}$. Maximize \eqref{eq:grid-objective} or its weighted version, replacing $G_n(K_n)$ by $g_{n,j_*}$ and $\Theta_{1-z_i}G_i(k_0)$ by $t_{i,0}$. Besides $z\in\Zset$ use real variables $t_{i,j},g_{i+1,j}$ for $1\le i<n$, $0\le j\le J$. Impose
\begin{align*}
 t_{i,j}&\le g_{i,j} &&(0\le j\le J),\\
 t_{i,j}&\le t_{i,j+1}+(1-z_i)h_j &&(0\le j<J),\\
 g_{i+1,j}&\le c_{i+1,j}-c_{i,j}+t_{i,j} &&(0\le j\le J),\\
 (g_{i+1,j}-g_{i+1,j-1})/h_{j-1}
 &\le(g_{i+1,j+1}-g_{i+1,j})/h_j &&(0<j<J).
\end{align*}
Fix $z$. For a convex cellwise affine $g$, backward substitution in the first two inequalities gives the largest $t_{i,j}$ as $\min_{\ell\ge j}\{g(k_\ell)+(1-z_i)(k_\ell-k_j)\}$. The convex piecewise-affine function $y\mapsto g(y)+(1-z_i)y$ has a rightmost minimum at a knot. To the left of that knot its running minimum over $[k,k_J]$ is constant. To the right it equals the function at $k$. Subtracting $(1-z_i)k$ proves cellwise affinity of $\Theta_{1-z_i}g$. For a cellwise affine obstacle the greatest convex minorant is cellwise affine as well, because interpolating the knot values of any convex minorant gives a larger convex minorant. Hence the last two inequalities realize the convex envelope at the knots.

Both operations preserve order. Every feasible row is bounded above by the exact row, and the exact rows are jointly feasible. The objective coefficients on $g_{n,j_*}$ and $t_{i,0}$ are $\alpha_n$ and $\alpha_i-\alpha_{i+1}$, respectively, all nonnegative. Thus the maximum at fixed $z$ is $V^\alpha(z)$. Each stage uses $O(J)$ rows with at most three nonzero coefficients per row.
\end{proof}

The program has $(n-1)(2(J+1)+1)$ variables. For $K_n$ between knots, interpolate the two neighboring terminal values in the objective. Outside $I$ use the affine tails of $G_n$, of slopes $-(1-z_{n-1})$ and $0$. To recover an extremal model, rerun \eqref{eq:primalrec} at an optimal $z$. Auxiliary rows that do not affect the objective can have slack.
\begin{corollary}\label{cor:grid-error}
For two integrable marginal chains with the same forward and contract, set $\epsilon_i=\sup_{k\in\R}|C'_i(k)-C_i(k)|$. For nonincreasing positive weights as in Theorem~\ref{thm:dividends},
\[
 |U'-U|\le\sum_{i<n}(\alpha_i+\alpha_{i+1})\epsilon_i+\alpha_n\epsilon_n.
\]
If $0\le C'_i-C_i\le e_i$, then
\begin{equation}\label{eq:onesided}
 -\sum_{i<n}\alpha_{i+1}e_i\le U'-U\le\sum_{i\le n}\alpha_i e_i.
\end{equation}
\end{corollary}
\begin{proof}
The survivor recursion holds on the whole real line with the infimum in $\Theta_a$ taken over $y\ge k$ and the global convex minorant. Both maps preserve order and commute with constants and thus are nonexpansive in the uniform norm. At fixed $z$ the error in $G_i$, and in $\Theta_{1-z_i}G_i$, is at most $E_i=2\sum_{l<i}\epsilon_l+\epsilon_i$. In the one-sided case the errors lie between $-\sum_{l<i}e_l$ and $\sum_{l\le i}e_l$, by induction using the difference of the two consecutive call curves. The weighted objective depends on $G_n(K_n)$ with coefficient $\alpha_n$ and on the surviving first moments with coefficients $\alpha_i-\alpha_{i+1}$. These first moments are obtained from the limit of $\Theta_{1-z_i}G_i(k)+(1-z_i)k$ as $k\to-\infty$. Their errors satisfy the same bounds. Summing with these nonnegative coefficients and maximizing over the common simplex gives the stated estimates.
\end{proof}

Rounding the sublaws gives a short proof of the grid attainment result of Hobson and Neuberger \cite[Theorem~2]{HN17}.

\begin{theorem}\label{thm:quotes}
Suppose the forward and call quotes at $k_0,\dots,k_J$ admit a chain in convex order supported in $I$. Let $\boldsymbol\mu^h$ be the grid laws given by linear interpolation of each call curve. For convex rewards $g_1,\dots,g_n$ of linear growth,
\[
 U_h:=U(\boldsymbol\mu^h)
 =\max\{U(\boldsymbol\mu):\boldsymbol\mu\text{ matches the quotes and forward and is supported in }I\},
\]
where the maximum ranges over chains satisfying Assumption~\ref{ass:marginals}.
\end{theorem}
\begin{proof}
Let $R$ round each $x\in I$ to its two neighboring knots with probabilities preserving its mean. For convex $f$ the interpolant $Rf$ is convex and dominates $f$. Thus $\lambda\cx\rho$ implies $\lambda R\cx\rho R$. Each quoted call is unchanged by interpolation, and the differences of successive call slopes, including the exterior slopes $-1,0$, determine the grid masses. Hence $\mu_iR=\mu_i^h$ for every completion.

Apply $R$ to every measure in Definition~\ref{def:sublaws}. Linearity and positivity preserve (a), and both convex orders persist. Each exercise slice, including the terminal residual, is rounded by $R$, so its reward increases weakly by Jensen's inequality. Lemma~\ref{lem:sublaws} realizes the rounded tuple. The grid laws themselves give equality.
\end{proof}

The theorem includes puts with arbitrary positive weights. For nonincreasing weights Proposition~\ref{prop:grid-lp} computes $U_h$ directly. The endpoint quotes $C_i(k_J)=0$, $C_i(k_0)=m-k_0$ imply the support restriction.

\begin{corollary}\label{cor:rates}
Under the assumptions of Theorem~\ref{thm:quotes}, for puts with $\alpha_1\ge\cdots\ge\alpha_n>0$ we have $0\le U_h-U\le(h/4)\sum_{i=1}^n\alpha_i$. If each $\mu_i$ has a density bounded by $\rho_i$ on the open cells, then
\[
 0\le U_h-U\le\frac{h^2}{8}\sum_{i=1}^n\alpha_i\rho_i.
\]
For nested grids whose mesh tends to zero, $U_h$ decreases to $U$.
\end{corollary}
\begin{proof}
The interpolation error of a convex call curve on a cell of width $d$ is at most $d/4$ since its slopes lie in $[-1,0]$, and at most $d^2\rho_i/8$ under the density bound. Apply the upper estimate of \eqref{eq:onesided}. Nonnegativity follows from Theorem~\ref{thm:quotes}. Nested refinement reduces the set of compatible completions and the error bound tends to zero.
\end{proof}

\begin{corollary}\label{cor:quotes}
For the puts of Corollary~\ref{cor:rates}, let $s_{i,j}$ be the chord slope on cell $j$, with $s_{i,-1}=-1$ and $s_{i,J}=0$, and set
\[
 e_i=\max_j h_j\frac{(s_{i,j}-s_{i,j-1})(s_{i,j+1}-s_{i,j})}{s_{i,j+1}-s_{i,j-1}}\le h/4,
\]
where a term with zero denominator is zero. For every compatible completion,
\[
 U_h-\sum_{i\le n}\alpha_i e_i\le U(\boldsymbol\mu)\le U_h.
\]
\end{corollary}
\begin{proof}
On cell $j$ the slopes lie between the adjacent chord slopes. The lines with those slopes through the respective endpoints lie below the call curve. The gap between their maximum and the chord is largest at their intersection and equals the expression inside the maximum. Apply \eqref{eq:onesided} and Theorem~\ref{thm:quotes}.
\end{proof}

For any positive put weights, one can compute a hedge for the grid laws by minimizing \eqref{eq:chain-cost} over piecewise-affine chains with knots in the union of the support grid and the payoff strikes. Interpolating there preserves the chain inequalities, slopes and cost. Extending all functions with outer slopes $-L$ and $0$ preserves domination of the puts.

\section{Examples}\label{sec:examples}
\subsection{Nested uniform smiles}\label{sec:uniform}
Let $\mu_i$ be uniform on $[m-b_i,m+b_i]$ with $0<b_1<b_2<b_3$, and use centered coordinates $x=X_i-m$, with strikes $K_i$ centered accordingly. A uniform restriction to an interval is the least element in convex order among submeasures of the uniform law with the same mass and barycenter. Indeed, any competitor places outside the interval the mass it removes from within, and subtracting the affine chord of a convex test function between the endpoints proves the claim. Hence the shadow of the bottom mass $p$ of $\mu_1$, which has barycenter $-b_1+b_1p$, is the restriction of $\mu_2$ to the interval of the same center and half-width $b_2p$. Dilation about their common center increases convex order.

At date two the exercised paths fill at most two intervals. For two intervals write $w_1,w_2$ for the masses and $c_1<c_2$ for the centers. Let $J_j=[c_j-b_3w_j,c_j+b_3w_j]$. If $J_1$ and $J_2$ are disjoint, the terminal shadow is the restriction of $\mu_3$ to $J_1\cup J_2$, by associativity. If they meet, it is the restriction to $[\bar c-b_3q,\bar c+b_3q]$ with $\bar c=(w_1c_1+w_2c_2)/q$ and $q=w_1+w_2$. To see this, compare the source with the merged interval through the integrals of their quantile functions over $[0,t]$, $0\le t\le q$. The source integral minus the target integral is concave on each of $[0,w_1]$ and $[w_1,q]$, since the quantile slopes are $2b_2$ and $2b_3$. It vanishes at $0$ and $q$. At $w_1$ it equals
\[
 \frac{w_1w_2}{q}\bigl(b_3q-(c_2-c_1)\bigr)\ge0 .
\]
Thus the merged interval dominates the source in convex order. A terminal interval $[A,B]$ contributes $\bigl((B-K_3)_+^2-(A-K_3)_+^2\bigr)/(4b_3)$ to the call penalty.

To obtain the left-curtain coupling of $\mu_i$ and $\mu_{i+1}$, observe that the shadow of $\mu_i|_{[-b_i,x]}$ is the restriction of $\mu_{i+1}$ to an interval whose endpoints
\[
 T_d(x)=\frac{(b_i-b_{i+1})x-b_i(b_i+b_{i+1})}{2b_i},\qquad T_u(x)=\frac{(b_i+b_{i+1})x+b_i(b_{i+1}-b_i)}{2b_i}
\]
are affine in $x$. The coupling sends $x$ to $T_u(x)$ with constant probability $(b_i+b_{i+1})/(2b_{i+1})$ and to $T_d(x)$ otherwise \cite{HLT16}.

\Needspace{5\baselineskip}
\subsection{Left-curtain couplings can be optimal}
\begin{example}\label{ex:uniform}
Take $m=4$, $(b_1,b_2,b_3)=(1,2,3)$, and centered strikes $(K_1,K_2,K_3)=(2/5,3/20,-3/20)$, corresponding to discounted strikes $(4.40,4.15,3.85)$. Consider the regime in which exercise at date two fills the gap to the left of the first shadow. Because this gap has mass $(1-p)/4$, we have $q=(1+3p)/4$ along this boundary. The date-two exercised population is then $[-2,-1+3p]$, which gives the terminal right endpoint $B_3=(-3+15p)/4$. Whenever the terminal strike lies in the resulting interval, substituting into \eqref{eq:headline} yields
\[
 V\bigl(p,(1+3p)/4\bigr)=\frac{231+272p-375p^2}{320}.
\]
The vertex of this quadratic occurs at $p=136/375$ and $q=261/500$, with date-one exercise cutoff $x_*=-103/375$. The date-two shadow of the paths exercised at date one is $[A_2,B_2]=[-511/375,11/125]$, so the newly exercised mass $q-p=239/1500$ exactly fills $[-2,A_2]$, and the date-three shadow forms the single interval $[A_3,B_3]=[-1261/500,61/100]$. By Theorem~\ref{thm:price}, these choices attain the value
\begin{equation}
 \frac{(K_3+3)^2}{12}+(K_1-K_2)p+(K_2-K_3)q-\frac{(B_3-K_3)^2}{12}
 =\frac{105121}{120000}\approx 0.876008.
 \label{eq:uniform-exact-value}
\end{equation}

To construct the hedge \eqref{eq:H}, let $F_2$ be the positive part of the line through $(A_3,K_3-A_3)$ and $(B_3,0)$, and let $F_1$ be the positive part of the line through $(A_2,K_2-A_2)$ and $(B_2,F_2(B_2))$. On their nonzero branches we have $\lvert F_2'\rvert=593/783$ and $\lvert F_1'\rvert=419/544$, together with the contact condition $F_1(x_*)=K_1-x_*$, which identifies the active branches in \eqref{eq:H}. Specifically, $H_1$ is positive below $x_*$, at date two, $H_2=g_2-F_2$ below $A_2$, $H_2=F_1-F_2$ on $[A_2,B_2]$, and $H_2=0$ above $B_2$, and at date three, $F_2$ is active on $[A_3,B_3]$ while $g_3$ is active outside it. Direct integration gives the static costs $34/1125$, $1051/56250$, and $496261/600000$, which sum to \eqref{eq:uniform-exact-value}. Overall, this hedge uses $(1,2,2)$ strikes plus stock and cash, and Lemma~\ref{lem:normal} converts this tuple in $\Lip$ into a chain of the same cost.

On a grid of mesh $1/80$, the discrete price is $U_h\approx 0.876010$, which lies about $1.8\cdot 10^{-6}$ above the exact value \eqref{eq:uniform-exact-value} and well within the density bound of $1.8\cdot 10^{-5}$. On the coarser uniform centered grid of mesh $1/4$ on $[-3,3]$, inserting $K_3=-0.15$ produces $25$ cells and $U_h\approx 0.87743$. By Corollary~\ref{cor:quotes}, $\sum_i e_i\approx 0.02865$, so every compatible completion has an upper price in $[0.84878,0.87744]$.

Finally, because the exercised paths at date two fill the lower tail $[-2,B_2]$ of mass $q$, Proposition~\ref{prop:lc} ensures that the successive left-curtain chain attains the same price.
\end{example}

\begin{figure}[htbp]
 \centering
 \begin{tikzpicture}[x=1.45cm,y=.6cm,font=\small]
 \definecolor{prior}{HTML}{345A72}
 \definecolor{fresh}{HTML}{B3CBCE}
 \begin{scope}
 \node[anchor=west,font=\footnotesize\bfseries] at (-3.6,2.75) {Example~\ref{ex:uniform}};
 \foreach \y/\a/\t in {2/1/1,1/2/2,0/3/3}{
   \node[anchor=east,font=\footnotesize] at (-3.12,\y) {date \t};
   \draw[fill=black!4,draw=black!55] (-\a,\y-.15) rectangle (\a,\y+.15);
 }
 \fill[fresh] (-1,1.85) rectangle (-.274667,2.15);
 \fill[prior] (-1.362667,.85) rectangle (.088,1.15);
 \fill[fresh] (-2,.85) rectangle (-1.362667,1.15);
 \fill[prior] (-2.522,-.15) rectangle (.61,.15);
 \end{scope}
 \begin{scope}[yshift=-2.55cm]
 \node[anchor=west,font=\footnotesize\bfseries] at (-3.6,2.75) {Example~\ref{ex:mixing}};
 \foreach \y/\a/\t in {2/1/1,1/2/2,0/3/3}{
   \node[anchor=east,font=\footnotesize] at (-3.12,\y) {date \t};
   \draw[fill=black!4,draw=black!55] (-\a,\y-.15) rectangle (\a,\y+.15);
 }
 \fill[fresh] (-1,1.85) rectangle (.115448,2.15);
 \fill[prior] (-1.557724,.85) rectangle (.673172,1.15);
 \fill[fresh] (-2,.85) rectangle (-1.941405,1.15);
 \fill[prior] (-2.198511,-.15) rectangle (1.235725,.15);
 \foreach \k in {-3,-2,-1,0,1,2,3}{
   \draw[black!60] (\k,-.5)--(\k,-.6);
   \node[below,font=\footnotesize] at (\k,-.58) {$\k$};
 }
 \node[anchor=west,font=\footnotesize] at (3.15,-.75) {$X_i-m$};
 \end{scope}
 \end{tikzpicture}
 \caption{Each bar spans the marginal support in centered coordinates. Light blue marks new early exercise and dark blue the shadow of earlier exercise. At date two the colored intervals meet in Example~\ref{ex:uniform}. In Example~\ref{ex:mixing} every path between them survives.}
 \label{fig:uniform}
\end{figure}
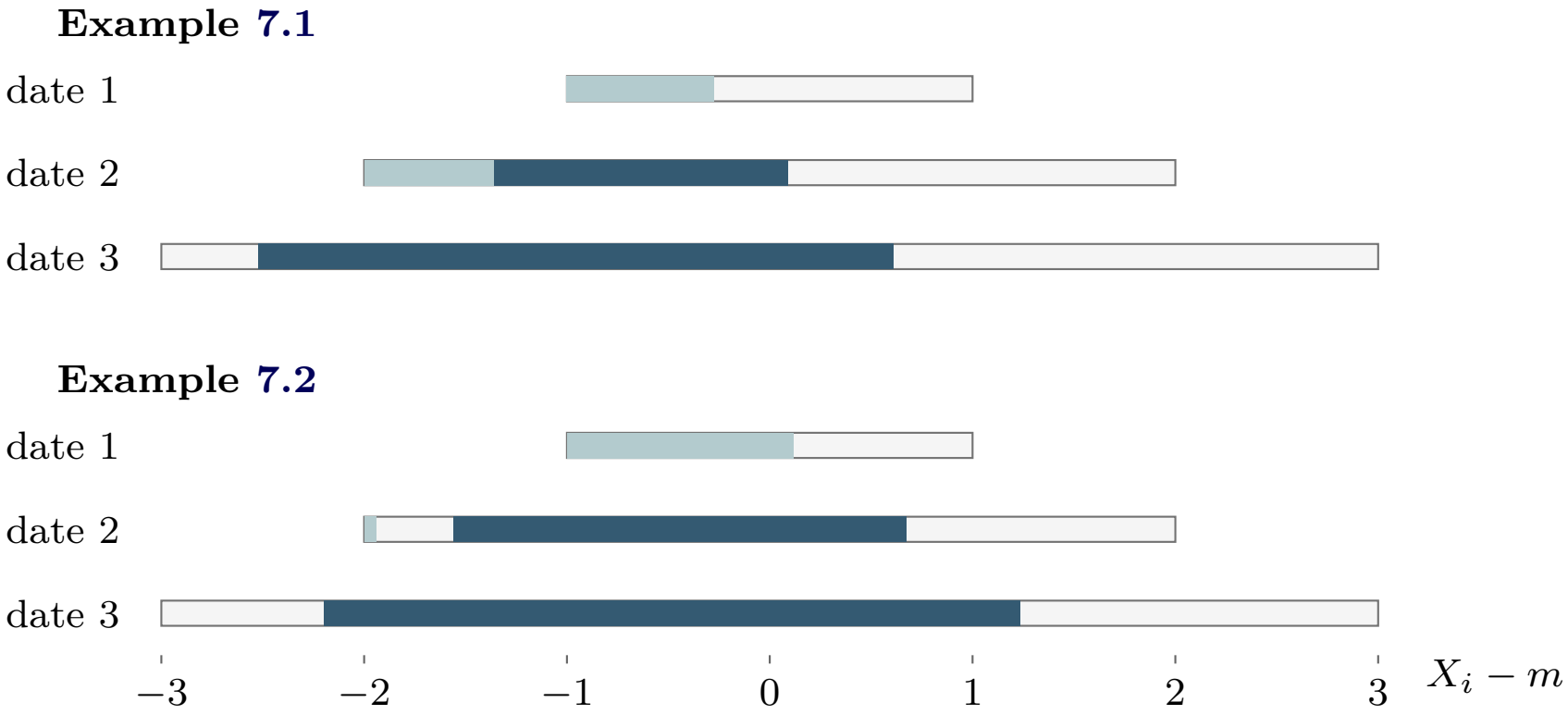

\Needspace{5\baselineskip}
\subsection{Interleaving populations}
\begin{example}\label{ex:mixing}
Keep the uniform laws of Example~\ref{ex:uniform} and take centered strikes $(4/5,0,-1/10)$. Write $w=q-p$. When $p>0$ and $0<w<(1-p)/4$ the new date-two exercise interval $[-2,y]$, $y=-2+4w$, lies strictly below the first shadow $[A_2,B_2]=[-1-p,-1+3p]$. Their date-three images overlap if $5w\ge1-2p$. In that region the terminal shadow is $[A,B]=[\bar c-3q,\bar c+3q]$, where $q\bar c=w(2w-2)+p(p-1)$, and
\[
 V(p,p+w)=\frac{(K_3+3)^2}{12}+\frac45p+\frac1{10}q
 -\frac{(B-K_3)_+^2-(A-K_3)_+^2}{12}.
\]

\emph{Exercise boundaries.} Put $x=2p-1$. In the interior of this region with $A<K_3<B$, set $r=(B-K_3)/(6q)$ and $s=1-r$. Differentiating with respect to $p$ and $w$ gives $K_1-x-s(B-x)$ and $K_2-y-s(B-y)$, respectively. Equating both to zero yields
\[
 r(x-y)=4/5,\qquad (1-r)B=-ry,\qquad B=K_3+6rq.
\]
Solving for $p$ and $w$ and imposing the shadow mean condition $(B-3q)q=w(2w-2)+p(p-1)$, we obtain
\[
 D=20r(11-9r),\qquad p=\frac{6(5r^2-6r+7)}{D},\qquad
 w=\frac{-30r^2+73r-23}{D},
\]
where $r$ solves the quartic equation
\[
 2700r^4-6600r^3+11543r^2+6390r-3905=0.
\]
Since this polynomial has positive derivative $10800r^3+r(23086-19800r)+6390$ on $(0,1)$ and changes sign between $0.38894$ and $0.38895$, it has a unique root in $(0,1)$. These bounds imply $0.557<p<0.559$ and $0.014<w<0.016$, confirming strict overlap as well as $y<A_2$ and $A<K_3<B$. By concavity, this stationary point is globally optimal, with
\[
 p^*\approx 0.5577,\qquad q^*\approx 0.5724,\qquad U\approx 1.0556.
\]

\emph{Hedge.} The two first-order conditions are precisely the contact equations $F(x)=K_1-x$ and $F(y)=K_2-y$ for $F(u)=s(B-u)^+$. Taking $F_1=F_2=F$ in \eqref{eq:H} yields
\[
 H_1(u)=r(x-u)^+,\qquad H_2(u)=r(y-u)^+,\qquad
 H_3(u)=s(B-u)^++r(A-u)^+,
\]
where $K_3=rA+sB$. Here the contacts determine the two exercise cutoffs, $F$ is affine on both shadow intervals, and $H_3$ coincides with $F$ on $[A,B]$ and with $g_3$ elsewhere. Consequently, both inequalities in the proof of Proposition~\ref{prop:slack} hold with equality, so the hedge costs $U$; the three components contribute approximately $0.1210$, $0.0002$, and $0.9344$, respectively.

\emph{Left-curtain value.} Every path with $y<X_2-m<A_2$ survives the second date (Figure~\ref{fig:uniform}). Under the successive left-curtain kernels of Section~\ref{sec:uniform}, the date-two Snell value at centered price $u$ is $\max\{-u,2/5+u/24\}$, switching at $-48/125$. Substituting both first-period branches gives the continuation value $\max\{-u,221/320+11u/64\}$, with exercise switching at $7/75$. Integrating yields
\[
 \frac12\int_{-1}^{7/75}\!\left(\frac{4}{5}-u\right)du+
 \frac12\int_{7/75}^1\!\left(\frac{221}{320}+\frac{11u}{64}\right)du
 =\frac{1249}{1200}\approx 1.0408.
\]
Because each kernel has only two destinations, its transition probabilities are fixed by the martingale condition even if the holder has access to extra information. Thus, the strict loss of about $0.0147$ stems purely from fixing the adjacent-date laws, whereas the price filtration alone attains $U$ by Corollary~\ref{cor:canonical}.
\end{example}

\Needspace{5\baselineskip}
\subsection{Atoms and randomization}
\begin{example}\label{ex:atomic}
Take $\mu_1$ and $\mu_2$ uniform on $\{2,4\}$ and $\{1,5/2,7/2,5\}$, respectively. Give $\mu_3$ masses $(1/4,1/2,1/4)$ at $(0,3,6)$, and set $(K_1,K_2,K_3)=(9/2,4,7/2)$. The sharp price is $401/240$. Table~\ref{tab:atomic-transport} gives the joint masses transported over the first period in an extremal model. Each row is a martingale transfer conditional on the decision in that row, and the atom $X_1=4$ is split between exercise and continuation. At date two, exercise all surviving mass at $1$ and continue the surviving mass at $7/2$ and $5$.

\begin{table}[htbp]
 \centering
 \caption{Date-one exercise decisions and joint masses transported to date two. The atom $X_1=4$ is split.}
 \label{tab:atomic-transport}
 \begin{tabular}{@{}rlcccc@{}}
 \toprule
 $X_1$ & Decision & $X_2=1$ & $X_2=5/2$ & $X_2=7/2$ & $X_2=5$\\
 \midrule
 $2$ & Exercise & $1/5$ & $1/4$ & $1/20$ & $0$\\
 $4$ & Exercise & $0$ & $0$ & $1/6$ & $1/12$\\
 $4$ & Continue & $1/20$ & $0$ & $1/30$ & $1/6$\\
 \bottomrule
 \end{tabular}
\end{table}

From $1$ and $5/2$ send mass to $\{0,3\}$. From $7/2$ and $5$ send already exercised mass to $\{3,6\}$ and surviving mass to $\{0,6\}$. The martingale constraint fixes each split. Summing the splits gives the prescribed terminal law, with exercised submeasure $(5/24,1/2,11/120)$ at $(0,3,6)$ and cumulative exercise masses $p=3/4$ and $q=4/5$. The European put value is $9/8$ and the terminal call penalty is $(6-7/2)\cdot 11/120$, so this model gives $401/240$. For the hedge \eqref{eq:H} take
\[
 F_1(x)=\tfrac{7}{10}(7/2-x)^++\tfrac14(6-x)^+,
 \qquad
 F_2(x)=\tfrac23(3-x)^++\tfrac14(6-x)^+ ;
\]
its three static costs are $9/40$, $47/240$ and $5/4$, again giving $401/240$.

Two restrictions each lose exactly $1/40$. First, if both adjacent bivariate laws are fixed to their left-curtain couplings, the sharp price is $79/48$, even when the filtration carries information beyond the stock price. The first left-curtain coupling aggregates the rows of Table~\ref{tab:atomic-transport} with the same initial price. In the second, the conditional probabilities of $X_3$ given $X_2=y$ are
\[
\begin{array}{c|ccc}
 y & 0 & 3 & 6\\ \hline
 1   & 2/3 & 1/3 & 0\\
 5/2 & 1/6 & 5/6 & 0\\
 7/2 & 0 & 5/6 & 1/6\\
 5   & 1/6 & 0 & 5/6
\end{array}
\]
The two destinations in each row fix the probabilities even conditional on $\mathfrak F_2$. The date-two Snell value is $4-y+\frac{19}{12}\ind_{\{y=5\}}$. From $X_1=2$ only $y\le7/2$ occurs, so exercise pays $5/2$ against continuation worth $2$. On $\{X_1=4\}$, martingality gives
$4\le7/2+(3/2)\Prob(X_2=5\mid\mathfrak F_1)$.
Continuation is thus worth at least $19/36>1/2$. Exercising at $2$ and continuing at $4$ gives $5/4+(19/12)(1/4)=79/48$.

Second, allow all calibrated price laws but use the price filtration. Exercising both initial atoms gives $3/2$. Otherwise $p\le1/2$, and we may defer any exercise at $X_2=5$ to maturity. On the terminal support $c_{7/2}=\tfrac56 c_3$, so $C_{\beta_3}(7/2)\ge\tfrac56 C_{\eta_2}(3)$. By \eqref{eq:tel} and $\eta_2\le\mu_2$,
\[
 \E[g_\tau(X_\tau)]\le\tfrac98+\tfrac12p+
 \int\bigl(\tfrac12-\tfrac56(y-3)^+\bigr)^+\,\mu_2(dy)
 \le\tfrac98+\tfrac14+\tfrac{13}{48}=\tfrac{79}{48}.
\]
The left-curtain chain with the preceding rule attains this bound.

In fact every optimizer in the larger filtration splits the atom at $4$. By Proposition~\ref{prop:slack}, all mass at $2$ exercises. The kink of $F_1$ at $7/2$ separates its destinations from those of exercisers at $4$. At $5/2$ only the previously exercised branch is active, so the first row of Table~\ref{tab:atomic-transport} follows from its mean. All mass at $1$ exercises by date two, with no new exercise at $7/2$ or $5$. If mass $a$ exercises at $4$, it sends $2a/3$ to $7/2$ and $a/3$ to $5$. The kink of $F_2$ at $3$ fixes the subsequent splits. Since $F_2(3)>g_3(3)$, all terminal mass at $3$ comes from exercisers, giving
\[
 \tfrac12=\tfrac14\cdot\tfrac13+\tfrac14\cdot\tfrac56+\tfrac1{20}\cdot\tfrac56+\tfrac23a
 =\tfrac13+\tfrac23a .
\]
Thus $a=1/4$. The flag affects the next transition. A coin independent of the entire price path would merely mix price-adapted rules.
\end{example}

\Needspace{5\baselineskip}
\subsection{Four dates}
\begin{example}\label{ex:four}
On the grid $(0,1,3,6)$, take $\mu_1=(0,1/2,1/2,0)$ and $\mu_{i+1}=\mu_iP$ for $i=1,2,3$, where
\[
 P=\begin{pmatrix}
 1&0&0&0\\ 1/3&1/2&1/6&0\\ 0&3/10&1/2&1/5\\ 0&0&0&1
 \end{pmatrix}.
\]
Backward induction under $P$ with discounted strikes $(7/4,3/2,5/4,1)$ gives $31/60$. With only the four marginals fixed, the upper price is $413/600$. An optimal tuple in $\Lip$ is
\[
 F_1=\tfrac35\bigl(\tfrac74-x\bigr)^++\tfrac{3}{20}(3-x)^+,\quad
 F_2=\tfrac15\bigl(\tfrac74-x\bigr)^++\tfrac{3}{10}(3-x)^+,\quad
 F_3=\tfrac13(3-x)^+,
\]
with costs $(0,1/24,1/10,41/75)$ in \eqref{eq:H}, summing to $413/600$. At $x=2$ the values $3/20,3/10,1/3$ are increasing, so this tuple lies outside $\Chain$.

We attain this cost even with all adjacent laws fixed to the left-curtain couplings. The successive masses at $1$ are $1/2,2/5,3/10,11/50$. After $0$ goes to itself, the shadow of the atom at $1$ uses all the target mass at $1$ and splits the excess between $0$ and $3$ to preserve the mean. Exercise mass $3/10$ at $1$ initially and keep it at $1$ for both of the first two transitions. Removing this diagonal mass leaves martingale rows. Exercise every surviving zero at dates two and three, giving $z=(3/10,7/15,3/5)$. At date three exactly the mass at $0,1$ has exercised. The final row from $1$ sends $2/75$ to $3$, so \eqref{eq:tel} gives
\[
 2/5+(3/10+7/15+3/5)/4-4/75=413/600.
\]
\end{example}

\subsection{Black--Scholes smiles}\label{sec:bs}
Take $S_0=K=100$, volatility $\sigma=0.2$, rate $r=0.05$, no dividends and dates $t_i=i/n$. The discounted stock is $X_t=100\exp(\sigma W_t-\sigma^2t/2)$ and $K_i=100e^{-rt_i}$. We estimate the Black--Scholes Bermudan price on a $4800$-step Cox--Ross--Rubinstein tree with exercise restricted to these dates.

For the robust price, stop $X$ on first hitting $B=400$ at time $\zeta$. The stopped process $Y_t=X_{t\wedge\zeta}$ is a martingale on $[0,B]$. Write $P(t,k;f)=\E[(k-fX_t/100)^+]$. For $0\le k\le B$ the reflection principle gives
\[
 P_{\mathcal L(Y_t)}(k)=P(t,k;100)-\tfrac14 P(t,k;1600).
\]
Indeed, with $a=-\sigma^2/2$ and $b=\log(B/100)$, reflection shifts the initial log price by $2b$ and weights the image density by $e^{2ab/\sigma^2}=1/4$. The put vanishes at the barrier. We obtain calls by parity and use the integer strikes from $0$ to $400$ together with $K_n$. Let $U_h$ be the sharp price for these quotes, and $U_{\lc}$ the Snell value in the price filtration of the successive left-curtain chain for the interpolated laws.

To bound the cost of stopping, put $\epsilon=B\Prob(\zeta\le1)$. Conditional Jensen and optional sampling give $0\le C_{\mathcal L(X_t)}-C_{\mathcal L(Y_t)}\le\epsilon$ for $t\le1$, since on $\{\zeta\le t\}$ the conditional mean of $X_t$ at the hitting time is $B$. With $\Phi$ the standard normal distribution function,
\[
 \Prob(\zeta\le1)=\Phi((a-b)/\sigma)+\tfrac14\Phi((-a-b)/\sigma)<2.08\cdot10^{-12}.
\]
On each open cell the density of $Y_{t_i}$ is bounded by the maximum $\rho_i=e^{\sigma^2 t_i}/(100\sigma\sqrt{2\pi t_i})$ of the lognormal density. The atom at $B$ lies on the grid. With $E_h=\sum_i\rho_i/8$, Corollary~\ref{cor:rates} and \eqref{eq:onesided} bound the upper price $U_X$ for the original smiles by
\[
 U_h-E_h-(n-1)\epsilon\le U_X\le U_h+n\epsilon,\qquad n\epsilon<10^{-8}\quad(n\le12).
\]

\begin{table}[htbp]
 \centering
 \caption{Black--Scholes smiles. The tree estimates the model price. The left-curtain and robust prices use the interpolated stopped laws. We round the grid error bound $E_h$ upwards.}
 \label{tab:bs}
 \begin{tabular}{@{}rrrrrrr@{}}
 \toprule
 $n$ & European & Tree & $U_{\lc}$ & $U_h$ & $E_h$ & LP variables\\
 \midrule
 2 & 5.5735 & 5.8385 & 6.4939 & 6.4974 & 0.0062 & 805\\
 4 & 5.5735 & 5.9564 & 6.9702 & 6.9765 & 0.0142 & 2415\\
 8 & 5.5735 & 6.0199 & 7.1808 & 7.2072 & 0.0315 & 5635\\
 12 & 5.5735 & 6.0426 & 7.2378 & 7.2811 & 0.0494 & 8855\\
 \bottomrule
 \end{tabular}
\end{table}

For twelve dates the interval for $U_X$ is $[7.23173,7.28106]$ after outward rounding, compared with a tree estimate of $6.0426$ (Table~\ref{tab:bs}). Even for two dates $U_{\lc}<U_h$ on the grid. The first marginal has atoms, and a holder observing only the price cannot split the cutoff atom.

\section{Open questions}\label{sec:conclusion}
Example~\ref{ex:atomic} gives a strict loss when the holder observes only prices. For general atomic marginals, can one compute the best price in that filtration without enumerating the exercise rules on price histories? Moreover, the hedge in Appendix~\ref{app:trees} uses a number of strikes that grows at most exponentially with the number of dates. How many are necessary in the worst case?

\appendix
\section{A finite panel of European quotes}\label{app:trees}
For unit weights we select finitely many call strikes from the full smiles. We first suppose that a compact interval $I=[\underline x,\overline x]$ contains the supports and $K_n$. The bound on the number of strikes will be independent of $I$.

\emph{The shadow map on $I$.} For every admissible input $f=C_\lambda$, the convex minorant in \eqref{eq:shadow} may be computed on $I$. The global minorant is $C_{\nu-S^\nu(\lambda)}$, and it agrees with $C_\nu-C_\lambda$ on both exterior affine tails, including their end points, because the source and its shadow have the same mass and mean. The minorant restricted to $I$ lies above the global one and agrees with it at the end points. At $\underline x$ its right slope is at least that of the global minorant, and at $\overline x$ its left slope is at most that of the global minorant. The exterior affine tails therefore extend it convexly to a global minorant, which proves equality on $I$. Similarly, in \eqref{eq:trim} one may restrict to $k\le u\le\overline x$ for $k\in I$.

\emph{Chords.} At $k\in I$,
\begin{equation}\label{eq:chords}
 \Gop_\nu f(k)=\max_{\substack{s,t\in I,\;0\le w\le1\\ws+(1-w)t=k}}
 \bigl\{C_\nu(k)-w C_\nu(s)-(1-w)C_\nu(t)+w f(s)+(1-w)f(t)\bigr\}.
\end{equation}
Indeed, the lower boundary of the convex hull of the graph of $C_\nu-f$ gives its greatest convex minorant. At an interior $k$ a supporting line meets this hull in a point or a segment whose endpoints belong to the graph. They give the required chord. At an endpoint of $I$ the barycenter constraint forces all weight there.

\emph{Trees.} Apply \eqref{eq:chords} and \eqref{eq:trim} backward on a tree whose nodes carry strikes and weights. A \emph{split} replaces a node of strike $u$ by two strikes in $I$ whose weighted average is $u$. Keep separate labels for coincident strikes. Each tree $\theta$ gives functions $f_i,\psi_i$ and numbers $\gamma_i\ge0$ by the following construction.
\begin{enumerate}
\item At maturity set $\psi_n=c_{K_n}$. Split the root of unit weight at $K_n$ to obtain a weighted sum of calls $f_n$.
\item For $i=n-1,\dots,1$ choose a cutoff $s\le u\le\overline x$ for each node $(w,s)$ of $f_{i+1}$. Put $\psi_i=\sum wc_u$ and $\gamma_i=\sum w(u-s)$. For $i\ge2$ split each node of $\psi_i$ to obtain $f_i$. At $i=1$ set $f_1=\psi_1$.
\end{enumerate}
Each $f_i$ is a mixture of calls of total weight one. The space $\mathbb T$ of such trees is compact. Use a full binary tree, allowing zero weights, with strikes in $I$ and conditional weights in $[0,1]$. The barycenter and cutoff constraints are closed. For a tree $\theta$ define
\begin{equation}\label{eq:static}
 H_i^\theta=f_i-f_{i+1}\ (i<n),\qquad H_n^\theta(x)=K_n-x+f_n(x),\qquad
 \Pi_\theta=\sum_{i=1}^n\pair{\mu_i}{H_i^\theta}.
\end{equation}
Both terms in $H_i^\theta$ are evaluated at the date-$i$ price. The costs and the $\gamma_i$ depend continuously on $\theta$.

\begin{proposition}\label{prop:tree}
For all $z\in\Zset$,
\begin{equation}\label{eq:min}
 V(z)=\min_{\theta\in\mathbb T}\Bigl\{\Pi_\theta+\sum_{i<n}\gamma_i+\sum_{i<n}(\delta_i-\gamma_i)z_i\Bigr\}.
\end{equation}
\end{proposition}
\begin{proof}
Expand $C_{\beta^z_n}(K_n)$ starting with \eqref{eq:chords}. At step $i$, applying \eqref{eq:trim} to each strike of $f_{i+1}$ contributes $\pair{\mu_i}{f_{i+1}-\psi_i}-(1-z_i)\gamma_i$ and leaves the weighted values of $C_{\beta^z_i}$ at the strikes of $\psi_i$. For $i\ge2$ these are expanded by \eqref{eq:chords}, contributing $\pair{\mu_i}{\psi_i-f_i}$ and leaving values of $C_{\eta^z_{i-1}}$. At $i=1$ the remaining input is $C_{\beta^z_1}=0$. All branch weights are nonnegative, so each branch attains its maximum independently once its parent is fixed, and
\[
 C_{\beta^z_n}(K_n)=\max_{\theta\in\mathbb T}
 \Bigl\{\pair{\mu_n}{c_{K_n}-f_n}+
 \sum_{i<n}\bigl[\pair{\mu_i}{f_{i+1}-f_i}-(1-z_i)\gamma_i\bigr]\Bigr\}.
\]
Substitution in \eqref{eq:vz} gives \eqref{eq:min}.
\end{proof}

\begin{lemma}\label{lem:chain-tree}
For a finite mixture of trees write $\bar f_i$, $\bar\gamma_i$ and $\bar\Pi$ for the averages of $f_i$, $\gamma_i$ and $\Pi_\theta$. There is a chain $F\in\Chain$ of cost at most
\[
 \bar\Pi+\sum_{i<n}\bar\gamma_i+
 \max_{z\in\Zset}\sum_{i<n}(\delta_i-\bar\gamma_i)z_i ,
\]
where $F_i$ has at most as many kinks as $\bar f_{i+1}$.
\end{lemma}
\begin{proof}
Write $m_i$ for the mean strike of $\bar f_i$. A split preserves mean strike and increases the call mixture by convexity in the strike. Raising a strike by $u-s$ reduces a call by at most $u-s$. Hence
\[
 m_n=K_n,\qquad m_i=m_{i+1}+\bar\gamma_i,\qquad
 \bar f_i\ge\bar f_{i+1}-\bar\gamma_i .
\]
Set $b_n=K_n$, $b_i=\max\{K_i,b_{i+1}+\bar\gamma_i\}$ backwards and $Q_i(x)=b_i-x+\bar f_i(x)$. Since $b_i\ge m_i$ and $\bar f_i(x)\ge x-m_i$, we have $Q_i\ge0$. Also $Q_i\ge K_i-x$ and $Q_i\ge Q_{i+1}$. Each $Q_i$ is convex with slopes in $[-1,0]$, so $F=(Q_2,\dots,Q_n)\in\Chain$.

By \eqref{eq:H} the static legs are $(g_1-Q_2)^+\le Q_1-Q_2$, then $Q_i-Q_{i+1}$ for $1<i<n$, and $Q_n$ at maturity. Relative to \eqref{eq:static} the spreads add constants $b_i-b_{i+1}$, and the terminal leg is unchanged. The cost is thus at most $\bar\Pi+b_1-K_n$. Iterating the recursion gives
\[
 b_1-K_n=\max_{1\le k\le n}\Bigl(K_k-K_n+\sum_{i<k}\bar\gamma_i\Bigr)
 =\sum_{i<n}\bar\gamma_i+\max_{z\in\Zset}\sum_{i<n}(\delta_i-\bar\gamma_i)z_i,
\]
since the vertices of $\Zset$ are $z_i=\ind_{\{i\ge k\}}$, $1\le k\le n$.
\end{proof}

\begin{theorem}\label{thm:panel}
Under Assumption~\ref{ass:marginals}, for unit weights there is an optimal chain $F\in\Chain$ with at most $n2^{n-i}$ kinks in $F_i$. The number of distinct strikes needed in each static leg is bounded as follows.
\[
 \begin{array}{c|ccc}
 \text{date} & 1 & 2\le i<n & n\\ \hline
 \text{strikes} & n\,2^{n-1}+1 & 3n\,2^{n-i} & 2n .
 \end{array}
\]
\end{theorem}
\begin{proof}
\emph{Compact supports.} Let $\mathcal D\subset\R^n$ be the compact convex hull of the points $(a_\theta,r_\theta)$ with $a_\theta=\Pi_\theta+\sum_{i<n}\gamma_i$ and $r_\theta=(\delta_i-\gamma_i)_{i<n}$. By Theorem~\ref{thm:price}, Proposition~\ref{prop:tree} and Sion's minimax theorem \cite{Sion},
\[
 U=\max_{z\in\Zset}\min_{(a,r)\in\mathcal D}(a+r\cdot z)
   =\min_{(a,r)\in\mathcal D}\max_{z\in\Zset}(a+r\cdot z).
\]
At a saddle point $z^*,(\bar a,\bar r)$, all of $\mathcal D$ satisfies $a+r\cdot z^*\ge U$, with equality at $(\bar a,\bar r)$. Only trees on the equality hyperplane can have positive weight in a representation of this point. By Carath\'eodory's theorem in that hyperplane \cite[Section~17]{Rockafellar}, at most $n$ trees suffice. Lemma~\ref{lem:chain-tree} gives a chain of cost at most $U$, hence exactly $U$. In each tree $f_{i+1}$ contains at most $2^{n-i}$ calls, giving the asserted kink bound.

\emph{Integrable marginals.} Take any calibrated martingale $X$. Clip $X_n$ to $[-M,M]$ and add a constant restoring mean $m$, obtaining $Y_n^M$. Put $Y_i^M=\E[Y_n^M\mid\mathfrak F_i]$. These martingales have compactly supported marginals and $\E|Y_i^M-X_i|\le\E|Y_n^M-X_n|\to0$. Their calls converge uniformly in strike, so their upper prices $U^M$ converge to $U$ by Corollary~\ref{cor:grid-error}.

Take the optimal chains $F^M$ just constructed. By \eqref{eq:chain-cost} and convex order, $F_1^M(0)\le U^M+\E|Y_1^M|$. As in Theorem~\ref{thm:B}, a subsequence converges locally uniformly to a chain $F\in\Chain$. Pass to a further subsequence on which the number of kinks at each level is constant and their ordered locations converge in $[-\infty,\infty]$. On each compact interval avoiding the finite limiting locations the functions are eventually affine. Thus the kink bounds persist. In \eqref{eq:chain-cost}, replacing $Y_i^M$ by $X_i$ costs $o(1)$ by the uniform Lipschitz bound. Dominated convergence at the fixed marginals gives $\Pi(F)=U$.

Finally $(g_1-F_1)^+$ has at most one kink in addition to those of $F_1$, since $K_1-x-F_1(x)$ is nonincreasing and $F_1\ge0$. The middle legs are differences of consecutive functions and the last is $F_{n-1}$. Replicating each change of slope by a call gives the stated counts.
\end{proof}

\begin{corollary}\label{cor:panel}
For a unit-weight put under Assumption~\ref{ass:marginals}, one can select strike sets of the sizes bounded in Theorem~\ref{thm:panel} such that calibration to these call prices and the forward alone gives the full-smile upper price.
\end{corollary}
\begin{proof}
Every calibrated completion prices the affine parts and calls in the hedge at the same cost $U$. Lemma~\ref{lem:superhedge} holds on all real paths, and the full-smile optimizer still matches the selected quotes.
\end{proof}

\end{document}